\documentclass[11pt]{article}
\usepackage[margin=1in]{geometry}
\usepackage[T1]{fontenc}
\usepackage{lmodern,microtype,amsmath,amssymb,amsthm,mathtools}
\usepackage{xcolor,tikz,enumitem}
\usepackage{booktabs,placeins,needspace}
\newcommand{\spn}[1]{\langle #1\rangle}
\usepackage[font=small,labelfont=bf,skip=6pt]{caption}
\usetikzlibrary{arrows.meta,calc,patterns,decorations.pathreplacing}
\usepackage[colorlinks=true,allcolors=blue]{hyperref}
\newif\ifbudget
 \budgettrue %includes the corollary on positive link budgets (Section 5.2)
\newif\iffinal
\finalfalse % \finaltrue for the build that is posted

\usepackage{soul}
\definecolor{revcream}{HTML}{FFF2B3}
\newif\ifrevmarks
\revmarksfalse
\iffinal\revmarksfalse\fi
\soulregister{\cite}{7}
\soulregister{\ref}{7}
\newcommand{\rev}[1]{\ifrevmarks{\sethlcolor{revcream}\hl{#1}}\else#1\fi}
\newtheorem{theorem}{Theorem}[section]
\newtheorem{lemma}[theorem]{Lemma}
\newtheorem{corollary}[theorem]{Corollary}
\newtheorem{proposition}[theorem]{Proposition}

\theoremstyle{definition}\newtheorem{definition}[theorem]{Definition}
\theoremstyle{remark}
\newcommand{\dist}{\operatorname{dist}}
\newcommand{\SC}{\operatorname{SC}}
\newcommand{\OPT}{\operatorname{OPT}}
\newcommand{\PoA}{\operatorname{PoA}}
\newcommand{\F}{\mathbb F}
\newcommand{\cA}{\mathcal A}
\definecolor{own}{HTML}{14785A}
\definecolor{oth}{HTML}{66727F}
\definecolor{new}{HTML}{C8551B}
\definecolor{flag}{HTML}{1F4E8C}
\definecolor{ink}{HTML}{1E354B}
\definecolor{teal}{HTML}{006964}
\tikzset{
 agent/.style={circle,draw=black!70,fill=white,inner sep=1pt,minimum size=5.6mm,font=\small},
 dot/.style={circle,draw=black!70,fill=white,inner sep=0pt,minimum size=2.6mm},
 ownlink/.style={own,line width=1.2pt},
 othlink/.style={oth,line width=1.1pt},
 newlink/.style={new,line width=1.2pt,dashed},
 lab/.style={font=\footnotesize,execute at begin node={\hyphenpenalty=10000\relax\exhyphenpenalty=10000\relax}},
}
\hypersetup{pdftitle={The Price of Anarchy of the Sum Network Creation Game Is Not Constant}}
\title{The Price of Anarchy of the\\ Sum Network Creation Game Is Not Constant}
\hypersetup{pdfauthor={Morteza Alimi, Davide Bilò, Hans Gawendowicz, Pascal Lenzner}}
\author{%
  Morteza Alimi\textsuperscript{1}\quad
  Davide Bilò\textsuperscript{2}\quad
  Hans Gawendowicz\textsuperscript{3}\quad
  Pascal Lenzner\textsuperscript{1}\\[.4em]
  {\small\textsuperscript{1}University of Augsburg, Augsburg, Germany}\\
  {\small\textsuperscript{2}University of L'Aquila, L'Aquila, Italy}\\
  {\small\textsuperscript{3}Hasso Plattner Institute, University of Potsdam, Potsdam, Germany}\\[.3em]
  {\small\ttfamily\href{mailto:morteza.alimi@uni-a.de}{morteza.alimi@uni-a.de}\quad
    \href{mailto:davide.bilo@univaq.it}{davide.bilo@univaq.it}}\\[-.15em]
  {\small\ttfamily\href{mailto:hans.gawendowicz@hpi.de}{hans.gawendowicz@hpi.de}\quad
    \href{mailto:pascal.lenzner@uni-a.de}{pascal.lenzner@uni-a.de}}%
}
\date{}
\begin{document}
\maketitle
\begin{abstract}
\noindent In the classical sum network creation game of Fabrikant, Luthra, Maneva, Papadimitriou and Shenker~\cite{FLMPS}, each of $n$
agents buys links to other agents at a price $\alpha$ per link and also pays the sum of the hop distances
from itself to all other agents. Demaine, Hajiaghayi, Mahini and Zadimoghaddam~\cite{DHMZ} conjectured that the price
of anarchy of this game is bounded by an absolute constant, for every price $\alpha$. We disprove this
conjecture. For infinitely many $n$ we construct strict Nash equilibria whose social cost is
$\Omega(\sqrt{\log n/\log\log n})$ times the optimum. Each is a strict equilibrium throughout a price
interval with $\alpha=o(n)$ and $\log\alpha/\log n\to1$, in the gap between the constant bounds
known for $\alpha<n^{1-\varepsilon}$ and for $\alpha>(1+\varepsilon)n$. At the price $\alpha=n^{1-\varepsilon}$, for
each fixed $\varepsilon$ with $0<\varepsilon<1/2$, the price of anarchy has limit superior at least
$\lceil1/\varepsilon\rceil-1$ as $n\to\infty$. The same networks are strict sum swap equilibria of unbounded
diameter, answering a question of Alon, Demaine, Hajiaghayi and Leighton~\cite{ADHL}.
\ifbudget
For suitable positive budgets, they are also strict equilibria of the bounded budget game of
Ehsani, Shokat Fadaee, Fazli, Mehrabian, Sadeghian Sadeghabad, Safari and Saghafian~\cite{EhsaniBG},
who asked whether positive budgets force bounded diameter in the sum version.
\fi

Our goal is to put almost all pairs of agents at maximum distance while making every link indispensable.
We use the recent flag construction of Cames van Batenburg and Korsky~\cite{CK}
and the polarity quotient of its compatibility graph due to Isham, Lakhotia, Monroe
and Petrini~\cite{ILMP}. A \emph{flag} is a nested sequence of subspaces of a finite vector space.
The quotient identifies each flag with its flag of orthogonal complements.
We show that in this network each link,
viewed from either endpoint, is the only first step on shortest paths to nearly a $1/d$ fraction
of the agents, where $d$ is the maximum degree. We choose a buyer for each link so that a new link can restore
at most two thirds as many of these destinations as one dropped link loses. This controls deviations
that change any number of links.
We have formally verified the main results in Lean~4.
\end{abstract}

\section{Introduction}\label{sec:intro}

Fabrikant, Luthra, Maneva, Papadimitriou and
Shenker~\cite{FLMPS} introduced the network creation game to model networks, such as the Internet, that
are built by selfish agents without central coordination. How much more expensive can a network be when
every agent buys links to minimize his own cost than when a planner chooses all the links? For the sum
version of the game, Demaine, Hajiaghayi, Mahini and Zadimoghaddam~\cite[Section~10]{DHMZ} conjectured that
the answer is a constant factor, whatever the price of a link.

A long line of work narrowed the range of prices for which no constant bound was known.
For every fixed $\varepsilon>0$, only the window
$n^{1-\varepsilon}\le\alpha\le(1+\varepsilon)n$ remained for sufficiently large $n$
(Section~\ref{sec:known}). We disprove the conjecture inside this window. The prices in our counterexamples are sublinear
in $n$, yet eventually exceed $n^{1-\varepsilon}$ for every fixed $\varepsilon>0$.

\subsection{The Game}\label{sec:game}

There are $n\ge2$ agents. Each agent $u$ chooses a set $S_u$ of other agents and buys a link to each of them.
We call $u$ a \emph{buyer} of the link $uv$ if $v\in S_u$.
A profile $S=(S_u)_u$ induces the simple undirected graph $G(S)$ on the agents in which $u$ and $v$ are
adjacent whenever $v\in S_u$ or $u\in S_v$. Either endpoint can create a link.
All agents can use the link in both directions, regardless of who buys it.
If both endpoints buy the same link, both pay and the graph contains just one edge.
At a price $\alpha>0$ per link, the cost of an agent $u$ and the social cost are
\[
 c_u(S)=\alpha|S_u|+\sigma_{G(S)}(u),\qquad \SC(S)=\sum_u c_u(S),\qquad\text{where }
 \sigma_G(u)=\sum_x\dist_G(u,x)
\]
is the \emph{distance sum} of $u$ in a graph $G$. Distances count hops, and they are infinite between
different components.

A profile $S$ is a \emph{Nash equilibrium} if no agent $u$ can lower his cost by replacing $S_u$ by another
set while the other sets stay fixed. It is a \emph{strict} Nash equilibrium if every replacement of $S_u$ by
a different set raises the cost of $u$. Let $\OPT(n,\alpha)$ be the minimum social cost, and let the
\emph{price of anarchy} $\PoA(n,\alpha)$ be the largest ratio $\SC(S)/\OPT(n,\alpha)$ of a Nash
equilibrium $S$.

For $\alpha\ge2$ a star is optimal. Indeed, a connected graph with $m$ edges has exactly $2m$ ordered
pairs of distinct agents at distance one. The other $n(n-1)-2m$ such pairs are at distance at least two.
A profile that induces this graph buys at least $m$ links, so its social cost is at least
$\alpha m+2m+2(n(n-1)-2m)=2n(n-1)+(\alpha-2)m$.
This is smallest for $m=n-1$, and a star in which every link is bought once attains it. Hence
\begin{equation}\label{eq:opt}
 \OPT(n,\alpha)=(n-1)(\alpha+2n-2)\qquad\text{for }\alpha\ge2 .
\end{equation}
If the centre buys all links, the star is even a strict Nash equilibrium: a deletion disconnects a leaf,
and a leaf that buys new links saves at most one hop per link.

\subsection{What Was Known}\label{sec:known}

\paragraph{General Bounds and Cheap Links.}
Fabrikant, Luthra, Maneva, Papadimitriou and Shenker~\cite{FLMPS} gave equilibria whose social cost
approaches three times the optimum and proved an $O(\sqrt{\alpha})$ upper bound for $\alpha\ge1$.
Lin~\cite{Lin} and, independently, Albers, Eilts, Even-Dar, Mansour and
Roditty~\cite{AEE} proved a constant bound for $\alpha=O(\sqrt n)$ (see also~\cite[Section~1]{DHMZ}).
The latter authors obtained an $O(n^{1/3})$ bound for all prices.
The best known general upper bound is $2^{O(\sqrt{\log n})}$, by Demaine, Hajiaghayi, Mahini
and Zadimoghaddam~\cite[Theorem~12]{DHMZ} together with the bounds for large prices below.
For every fixed $\varepsilon>0$ and all sufficiently large $n$, Theorem~10 of~\cite{DHMZ} gives
$\PoA(n,\alpha)\le 4.667\cdot3^{\lceil1/\varepsilon\rceil}+8$ for $1\le\alpha<n^{1-\varepsilon}$.
For $\alpha<1$ every missing link pays for itself, so the complete graph is the only
equilibrium graph and is optimal. For fixed nonintegral $\alpha>2$, Graham, Hamilton, Levavi
and Loh~\cite{GHLL} showed that the price of anarchy even tends to one.

\paragraph{Expensive Links and the Tree Conjecture.}
The interest in trees stems from a simple bound. Every tree in equilibrium costs less than five
times the optimum~\cite{FLMPS}. The original tree conjecture~\cite{FLMPS} would imply that above
some absolute price every strict equilibrium is a tree. The strict equilibria with cycles
in~\cite{AEE} ruled this out. Mamageishvili, Mihal\'ak and M\"uller~\cite{MMM} even constructed equilibria with cycles
at $\alpha=n-3$ for arbitrarily large $n$. The revised \emph{tree conjecture} asks whether every
equilibrium is a tree for $\alpha>n$.

Albers, Eilts, Even-Dar, Mansour and Roditty~\cite{AEE} proved the tree property for
$\alpha\ge12n\lceil\log_2 n\rceil$. Mihal\'ak and Schlegel~\cite{MS} brought the threshold down to
$\alpha>273n$, followed by Mamageishvili, Mihal\'ak and M\"uller~\cite{MMM} for $\alpha\ge65n$,
\`Alvarez and Messegu\'e~\cite{AMstructure} for $\alpha>17n$, and Bil\`o and Lenzner~\cite{BL} for
$\alpha>4n-13$ when $n\ge4$. Dippel and Vetta proved the tree property first for
$\alpha>3n-3$~\cite{DVfirst} and then for $\alpha>2n$~\cite{DV}.

A constant price of anarchy can hold even if some equilibria contain cycles. \`Alvarez and
Messegu\'e~\cite{AMstructure} proved a constant bound for $\alpha>9n$. By bounding the size of
biconnected components, \`Alvarez and Messegu\'e Buisan~\cite{AM} obtained a constant bound for
$\alpha>(1+\varepsilon)n$ for every fixed $\varepsilon>0$. Thus, along any sequence on which the price
of anarchy tends to infinity, necessarily $\log\alpha/\log n\to1$ and $\alpha\le(1+o(1))n$.

\subsection{Results}\label{sec:results}

A \emph{flag} is a sequence of subspaces, each properly contained in the next.
For example, when $k=2$, an agent in our network is a pair $X_2\subset X_4$ of subspaces of $\F_q^5$
with $\dim X_2=2$ and $\dim X_4=4$. In general, each agent is a flag of dimensions $2,4,\dots,2k$
in $\F_q^{\,2k+1}$, where $\F_q$ is the field with $q$ elements. Section~\ref{sec:graph} gives
the full construction and specifies which pairs of flags are linked.

The underlying network is the polarity quotient studied by Isham, Lakhotia, Monroe
and Petrini~\cite[Theorem~1.1]{ILMP}. They determined its order, maximum degree and
diameter. We show that its edges can be assigned to the agents so that the same
profile is a strict equilibrium at every price in the stated interval. The key issue
is to control an agent's gain from replacing an arbitrary set of purchases.

\newcommand{\ThmMainText}{%
Let $k\ge2$ be an integer and $q\ge2^{15}k^5$ a prime power, and put $d=(q+1)^k$ and $P=d^{2k-1}$. There is a
graph $G$ with $n$ vertices, where $q^{2k^2}\le n\le d^{2k}$, with maximum degree at most $d$ and diameter
$2k$, and there is a profile $S$ with $G(S)=G$ that is a strict Nash equilibrium for every price $\alpha$ with
$8P/d\le\alpha\le\frac56P$. For each of these prices, $\SC(S)/\OPT(n,\alpha)\ge k\,(1-3/d)$.}
\begin{theorem}\label{thm:main}
\ThmMainText
\end{theorem}

In terms of the number of agents, the ratio grows as follows.

\begin{corollary}\label{cor:asym}
For each integer $k\ge2$, let $q_k$ be the least power of two with $q_k\ge2^{15}k^5$, and let $n_k$ and $S_k$
be the number of agents and the profile of Theorem~\ref{thm:main} for $q=q_k$. Then, uniformly over the prices
$\alpha$ of Theorem~\ref{thm:main}, as $k\to\infty$,
\[
 \frac{\SC(S_k)}{\OPT(n_k,\alpha)}\ \ge\ (1-o(1))\,k,\qquad
 k=\Theta\Bigl(\sqrt{\frac{\log n_k}{\log\log n_k}}\Bigr),\qquad
 \frac{\alpha}{n_k}\to0,\qquad \frac{\log\alpha}{\log n_k}\to1 .
\]
In particular, the price of anarchy of the sum network creation game is not bounded by a constant.
\end{corollary}

For a fixed exponent, the price $n^{1-\varepsilon}$ lies in the interval of Theorem~\ref{thm:main} for a suitable
$k$ and all large $q$.

\begin{corollary}\label{cor:price}
For every fixed $\varepsilon$ with $0<\varepsilon<1/2$,
\[
 \limsup_{n\to\infty}\PoA(n,n^{1-\varepsilon})\ \ge\ \lceil1/\varepsilon\rceil-1 ,
\]
and the witnessing equilibria are strict.
\end{corollary}

The upper bound in~\cite[Theorem~10]{DHMZ} for prices below $n^{1-\varepsilon}$ also bounds
the price of anarchy at $\alpha=n^{1-\varepsilon}$ by a constant exponential in $1/\varepsilon$, if it is
applied with a slightly smaller fixed $\varepsilon$. The limit superior in Corollary~\ref{cor:price} therefore lies
between $\lceil1/\varepsilon\rceil-1$ and $2^{O(1/\varepsilon)}$.

\paragraph{Swap Equilibria.}
In the basic network creation game of Alon, Demaine, Hajiaghayi and Leighton~\cite{ADHL}, links have no
designated buyers and no price. A vertex $u$ of a graph may \emph{swap} an incident edge $uv$ for an edge $uz$ with
$z\notin\{u,v\}$; if $uz$ is already an edge, the swap deletes $uv$. The graph is a \emph{sum swap
equilibrium} if no swap decreases the distance sum of the vertex that makes it, and a \emph{strict} one if
every swap increases it. The authors proved that the diameter of a sum swap equilibrium is at most $2^{O(\sqrt{\log n})}$, conjectured a polylogarithmic
upper bound, and asked whether the diameter can exceed three~\cite[Section~1]{ADHL}. In a correction, Alon, Demaine,
Hajiaghayi, Kanellopoulos and Leighton~\cite{ADHKL} gave an eight-vertex example of diameter three.
The next theorem answers the question and is consistent with the polylogarithmic conjecture.

\begin{theorem}\label{thm:swap}
For every integer $k\ge2$ and every prime power $q\ge2^{15}k^5$, the graph $G$ of Theorem~\ref{thm:main} is a strict
sum swap equilibrium of diameter $2k$: if a vertex deletes an incident edge, or swaps it for an edge to a
nonadjacent vertex, its distance sum increases. In particular, there are strict sum swap equilibria with $n$ vertices
and diameter $\Theta(\sqrt{\log n/\log\log n})$ for infinitely many~$n$.
\end{theorem}

\ifbudget
\paragraph{Positive Budgets.}
In the bounded budget game of Ehsani, Shokat Fadaee, Fazli, Mehrabian, Sadeghian Sadeghabad,
Safari and Saghafian~\cite{EhsaniBG}, agent $u$ buys exactly $b_u$ links at no charge.
In the sum version, each agent minimizes his distance sum, while the social cost is the diameter.
With unit budgets, every equilibrium has diameter at most four. For arbitrary positive budgets,
the authors bounded the diameter of connected equilibria by $2^{O(\sqrt{\log n})}$ and asked
whether a constant bound still holds~\cite[Theorems~4.1 and~6.9 and Section~8 of the arXiv version]{EhsaniBG}.
Corollary~\ref{cor:budget} answers this question. With suitable positive budgets differing by at most
one, the networks of Theorem~\ref{thm:main} are strict equilibria of diameter $2k$, even though the same
budgets allow diameter two.
\fi

\paragraph{Formal Verification.}
Our Lean~4 formalization~\cite{ABGLLean} verifies Theorems~\ref{thm:main} and~\ref{thm:swap}
and Corollaries~\ref{cor:asym} and~\ref{cor:price}.%
\ifbudget{} The formalization also covers Corollary~\ref{cor:budget} on positive budgets.\fi{}
As in the proof below, we use the exact reachability test~\eqref{eq:incidence}
and the first-step count of Lemma~\ref{lem:count} to prove the estimates in
Lemma~\ref{lem:transfer}. We also verified the deterministic choice of buyers
in Lemma~\ref{lem:buyers} and the bound~\eqref{eq:margin} for every unilateral deviation.
For the flag geometry we build on the
\href{https://github.com/woutercvb/wewantmoore/tree/d59bd80ea93fabb9faf769e790ab47692645e022}{Lean development}
of Cames van Batenburg and Korsky~\cite{CK}.

\subsection{Overview of the Proof}\label{sec:overview}

This section sketches the argument; the complete proofs are in Sections~\ref{sec:suff} to~\ref{sec:proofs}.

\paragraph{Networks in Which Almost Everybody Is Far Away.}
Let $G$ be a graph with maximum degree at most $d$ and diameter $L$, and put $P=d^{L-1}$. At most $d^i$
vertices are at distance $i$ from a vertex, so $G$ has at most about $d^L$ vertices. Suppose that its number
$n$ of vertices is close to $d^L$, and that $d$ is large. Then each vertex has all but about $n/d$ vertices
at distance exactly $L$, so the distance sums alone contribute about $Ln^2$ to the social cost. For
$\alpha=o(n)$ the star costs about $2n^2$ by~\eqref{eq:opt}, so the ratio is at least about $L/2$. The
question is why no agent buys shortcuts or replaces his links by better ones.

\begin{figure}[!htb]\centering
\begin{tikzpicture}[x=1cm,y=0.68cm,>=Latex]
\foreach \x in {4.0,6.1} \draw[oth!45,densely dotted] (\x,-2.5)--(\x,2.5);
\node[agent,draw=own,fill=own!14] (u) at (0,0) {$u$};
\foreach \i/\y/\lb in {1/1.9/{v_1},2/0.65/{v_2},4/-1.9/{v_d}}{
  \node[agent] (v\i) at (1.9,\y) {$\lb$};
  \draw[black!65,line width=.9pt] (u)--(v\i);
  \fill[oth!14] (v\i.east)--(8.0,\y+0.5)--(8.0,\y-0.5)--cycle;
  \draw[oth!55] (8.0,\y+0.5)--(v\i.east)--(8.0,\y-0.5);
  \draw[own,fill=own!16] (8.15,\y-0.5) rectangle (9.85,\y+0.5);
  \node[lab] at (9.0,\y) {$A_{u\lb}$};
}
\node at (1.9,-0.55) {$\vdots$};
\node at (9.0,-0.55) {$\vdots$};
\draw[decorate,decoration={brace,amplitude=5pt}] (10.0,2.4)--(10.0,-2.4);
\node[lab,align=left,anchor=west] at (10.25,0) {private targets:\\ nearly $P$ per link\\ on average};
\node[lab,anchor=east] at (-0.45,-3.05) {hops from $u$:};
\foreach \x/\t in {0/0,1.9/1,4.0/2,6.1/3,9.0/4} \node[lab] at (\x,-3.05) {\t};
\node[lab,anchor=east] at (-0.45,-3.6) {agents:};
\foreach \x/\t in {0/{1},1.9/{\le d},4.0/{\le d^2},6.1/{\le d^3}} \node[lab] at (\x,-3.6) {$\t$};
\node[lab] at (9.0,-3.6) {almost all};
\end{tikzpicture}
\caption{The view of a vertex $u$ of degree $d$ for $L=4$, so that $P=d^3$. Each edge $uv_i$ leads to at most
$(1+2/d)P$ vertices within four hops (grey). The private targets of $uv_i$ (green) are the vertices at
distance four from $u$ to which every shortest path from $u$ starts with $uv_i$.}
\label{fig:tree}
\end{figure}
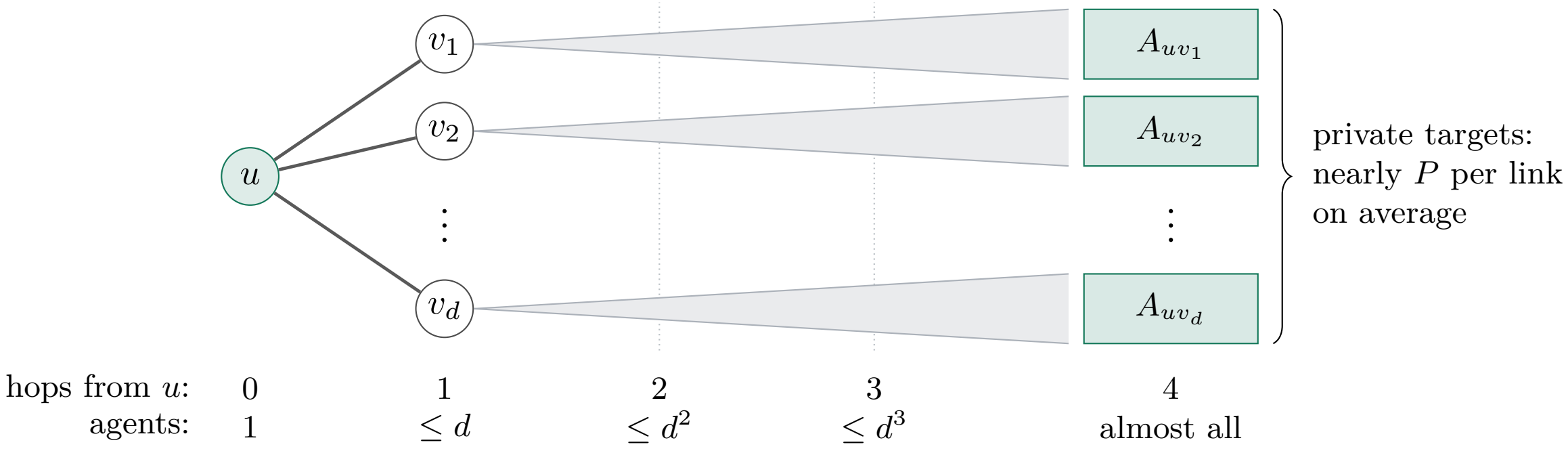

\paragraph{Every Link Is Needed, and One New Link Helps Little.}
Assume that each link has a single buyer. Fix a vertex $u$. All other vertices are reached
within $L$ hops through the at most $d$ links of $u$, at
most about $P$ vertices through each link. As there are nearly $dP$ vertices, most of them are reached
through one link only. We call a vertex $x$ a \emph{private target} of the link $uv$, seen from $u$, if
$\dist(u,x)=L$ and every shortest path from $u$ to $x$ starts with $uv$ (Figure~\ref{fig:tree}). In our networks
every link has at least $\frac{15}{16}P$ private targets from each endpoint. Deleting the edge therefore costs the acting vertex
at least $\frac{15}{16}P$ hops. A new link $uz$ shortens the route from $u$ to $x$ only if $\dist(z,x)\le L-2$, since
the old distance was at most $L$. At most about $P/d$ vertices are so close to $z$, and a new link saves at
most $2P/d$ hops in total~\eqref{eq:savings}. Hence, for prices between $2P/d$ and $\frac{15}{16}P$, no agent
gains by dropping one link or by buying one link.

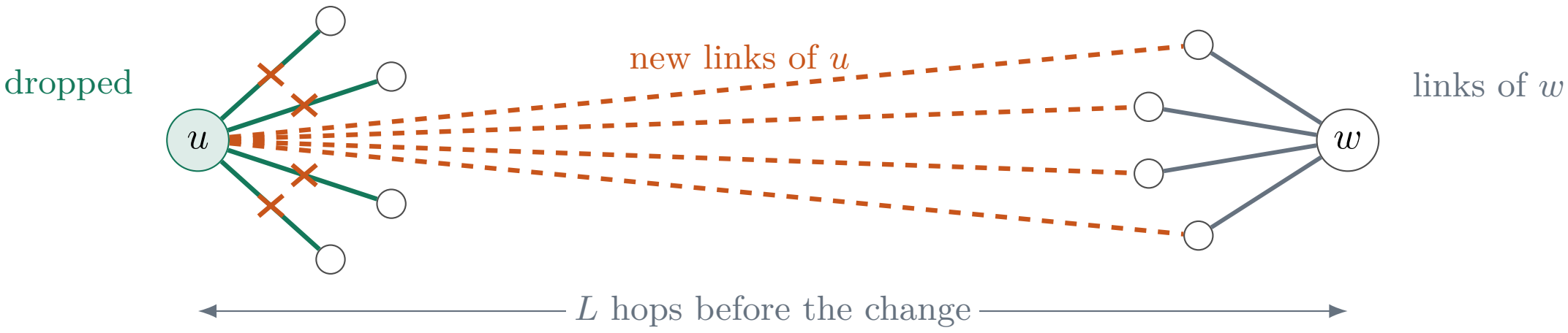
\begin{figure}[!htb]\centering
\begin{tikzpicture}[x=1cm,y=0.72cm,>=Latex]
\node[agent,draw=own,fill=own!14] (u) at (0,0) {$u$};
\foreach \i/\x/\y in {1/1.2/1.5,2/1.75/0.8,3/1.75/-0.8,4/1.2/-1.5}{
  \node[dot] (a\i) at (\x,\y) {};
  \draw[ownlink] (u)--(a\i);
  \draw[new,line width=1.2pt] ($(u)!0.55!(a\i)+(-0.11,-0.13)$)--++(0.22,0.26) ($(u)!0.55!(a\i)+(-0.11,0.13)$)--++(0.22,-0.26);
}
\node[agent] (w) at (10.4,0) {$w$};
\foreach \i/\x/\y in {1/9.05/1.2,2/8.6/0.42,3/8.6/-0.42,4/9.05/-1.2}{
  \node[dot] (b\i) at (\x,\y) {};
  \draw[othlink] (w)--(b\i);
  \draw[newlink] (u)--(b\i);
}
\node[lab,text=new,fill=white,inner sep=1.5pt] at (4.9,1.05) {new links of $u$};
\node[lab,text=own,anchor=east] at (-0.45,0.7) {dropped};
\node[lab,text=oth,anchor=west] at (10.85,0.7) {links of $w$};
\draw[oth,<->] (0,-2.15)--(10.4,-2.15);
\node[lab,text=oth,fill=white,inner sep=2pt] at (5.2,-2.15) {$L$ hops before the change};
\end{tikzpicture}
\caption{Copying: $u$ drops all his links (crossed out) and buys links to all neighbours of an
agent $w$ at distance $L$ (dashed). Afterwards $u$ is at least as close to every third agent as $w$ was before the change.}
\label{fig:copy}
\end{figure}

\paragraph{Many Changes at Once.}
After deletions, a new link $uz$ can do more. To restore the old distance of a lost private
target, a path starting with $uz$ has $L-1$ hops left, one more than for a strict improvement.
The rest of the path avoids $u$ and uses only old edges. Thus $uz$ can restore the distance
only if the target was within $L-1$ hops of $z$ in the old graph.
Up to about $P$ vertices are that close to $z$, as many as a dropped
link has private targets, so several new links could undo the damage of several deletions. In our networks
this does happen for some choices of buyers, at every price (Figure~\ref{fig:copy}). Every degree is $d$ or $d-1$,
so at least $n/2$ vertices have the same degree. Among these choose $u$ with largest distance sum.
At most $2n/d<n/2$ vertices lie within $L-1$ hops of $u$ (Section~\ref{sec:mainproof}).
Thus some $w$ in the same degree class satisfies $\dist_G(u,w)=L$ and $\sigma_G(w)\le\sigma_G(u)$.
If $u$ buys all his incident links, he can drop them and buy a link to every neighbour of $w$ at the same expense. A shortest path from $w$ to a third agent $x$ avoids $u$, since $u$ is $L$ hops
from $w$; replacing its first vertex $w$ by $u$ gives a path of the same length from $u$ to $x$. As $w$ itself
is now two hops away, the new distance sum of $u$ is at most
$\sigma_G(w)-L+2\le\sigma_G(u)-(L-2)$. So the
choice of buyer for each link matters.

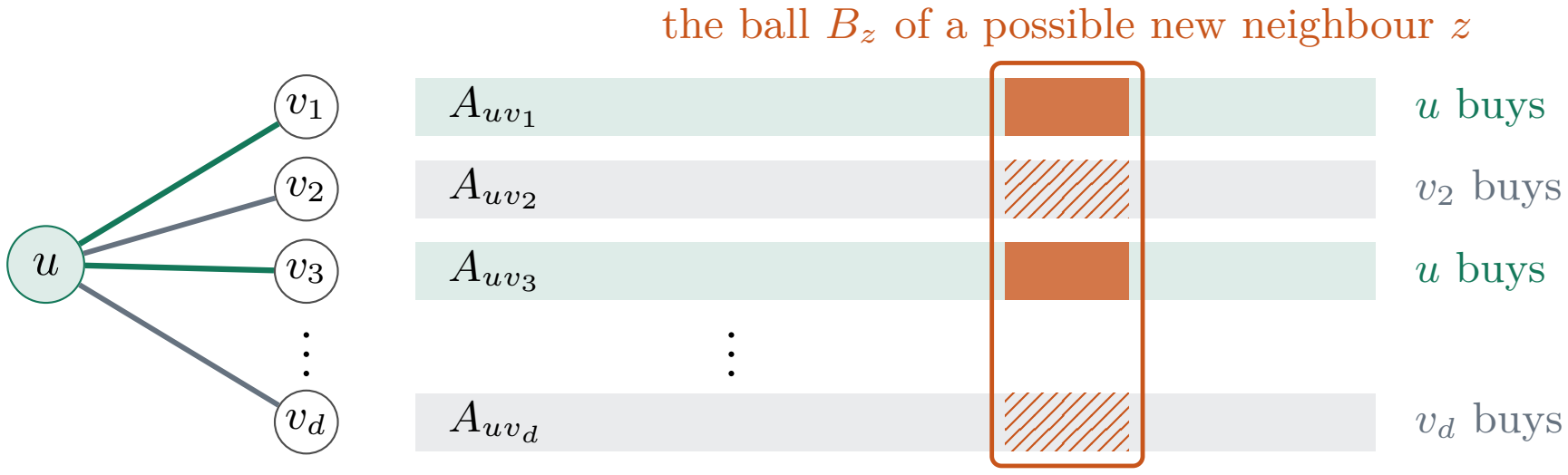
\begin{figure}[!htb]\centering
\begin{tikzpicture}[x=1cm,y=1cm,>=Latex]
\node[agent,draw=own,fill=own!14] (u) at (0,0.05) {$u$};
\foreach \i/\y/\st/\fl/\lb/\buyerlabel in {1/1.2/ownlink/own/{v_1}/{$u$ buys},2/0.6/othlink/oth/{v_2}/{$v_2$ buys},3/0/ownlink/own/{v_3}/{$u$ buys},4/-1.1/othlink/oth/{v_d}/{$v_d$ buys}}{
  \node[agent,minimum size=4.6mm,font=\footnotesize] (v\i) at (1.9,\y) {$\lb$};
  \draw[\st] (u)--(v\i);
  \fill[\fl!14] (2.7,\y-0.21) rectangle (9.7,\y+0.21);
  \node[lab,anchor=west] at (2.8,\y) {$A_{u\lb}$};
  \node[lab,anchor=west,text=\fl] at (9.85,\y) {\buyerlabel};
}
\node at (1.9,-0.5) {$\vdots$};
\node at (5.0,-0.5) {$\vdots$};
\foreach \y in {1.2,0} \fill[new!80] (7.0,\y-0.21) rectangle (7.9,\y+0.21);
\foreach \y in {0.6,-1.1} \fill[pattern=north east lines,pattern color=new] (7.0,\y-0.21) rectangle (7.9,\y+0.21);
\draw[new,line width=.9pt,rounded corners=2pt] (6.9,-1.42) rectangle (8.0,1.52);
\node[lab,text=new] at (7.45,1.78) {the ball $B_z$ of a possible new neighbour $z$};
\end{tikzpicture}
\caption{Here $u$ has degree $d$. Each row shows the private targets of one link. Green rows belong to links that
$u$ buys and can drop. The column is the ball $B_z$ of a vertex $z$ that is not adjacent to $u$: about
$P$ vertices, and at most $\rho P$ of them in each row. A new link $uz$ can bring vertices back to distance
$L$ only inside the column, and this matters only in the green rows: the solid part of the column is
$\cA_u\cap B_z$. The hatched part belongs to links that stay.}
\label{fig:rows}
\end{figure}

\paragraph{Choosing the Buyers.}
The graph is fixed. Let $\cA_u$ consist of the private targets of all the links that $u$ buys.
These are the only private targets that $u$ can lose. A new link $uz$ can restore only targets in
the ball $B_z$ of radius $L-1$ around $z$. The number of targets it can restore is therefore at most
$|\cA_u\cap B_z|$ (Figure~\ref{fig:rows}). A bound for each link separately would be enough for a
single swap. For an agent who drops many links at once, we need to bound the sum of the contributions
from \emph{all} the links he buys.

To see why such a choice of buyers should exist, imagine choosing one buyer for each edge by a fair coin.
Fix distinct nonadjacent vertices $u,z$. The expected value of $|\cA_u\cap B_z|$
is at most $|B_z|/2$, about $P/2$.
Each individual link $uv$ contributes at most $|B_v\cap B_z|$. Our networks satisfy
$|B_v\cap B_z|\le\rho P$ for $v\ne z$, where $\rho$ is much smaller than $1/\ln n$.
This leaves room to keep the total at most $5P/8$ for every such pair simultaneously.

We achieve this \emph{deterministically}, in polynomial time (Lemma~\ref{lem:buyers}).
After making the degrees even with an auxiliary vertex, we decompose the edges into cycles.
Orienting a cycle gives each vertex on it one outgoing edge. Reversing the cycle exchanges
the two incident edges at each vertex and can change the contribution to $|\cA_u\cap B_z|$.
We choose directions one at a time, tracking a product for each ordered nonadjacent pair.
The two possible multipliers average to one, so one direction keeps the sum of the products
from increasing. After removing the auxiliary edges, each vertex buys its outgoing edges,
which account for half its degree, rounded up or down.

A new link thus restores at most $\frac58P$ lost targets, while each dropped link loses
at least $\frac{15}{16}P$. A new link makes up for at most two thirds of a dropped link.
Suppose that an agent drops $t$ links and buys $s\ge1$ new links that restore all private targets of the dropped links.
Then $s\ge\frac32t$, so the $s-t\ge\frac s3$ additional links cost at least $\frac s3\alpha$, which exceeds the
at most $2sP/d$ hops that the new links can save once $\alpha\ge8P/d$. If some targets remain farther away, each costs at least one extra hop.
By counting a suitable fraction of that hop, we can treat every deviation in one calculation.
In fact, each purchase added or dropped contributes at least $\alpha/20$ to the lower bound
on the cost increase~\eqref{eq:margin}.

\paragraph{The Flag Graphs of Cames van Batenburg and Korsky.}
The main ingredient is the recent construction of Cames van Batenburg and Korsky~\cite{CK}.
For each fixed $\ell$, their graphs of maximum degree $d$ and diameter $\ell$ have
$(1-o(1))d^\ell$ vertices as $d\to\infty$, asymptotically attaining the Moore bound.
The key is that from any vertex there are only about as many walks of length at most $\ell$
as there are destinations. Since every destination is reached, almost all are reached just once.
For an equilibrium, we also need many private targets for \emph{each} link and small overlaps between balls.
To prove both properties we analyse walks in the bipartite graph of compatible flags underlying
their construction. Isham, Lakhotia, Monroe and Petrini~\cite{ILMP} introduced the polarity
quotient of this bipartite graph. We use that quotient as the network.

For our parameters the flags are chains of subspaces of $V=\F_q^{\,h}$ with $h=2k+1$.
An \emph{even flag} is a chain of subspaces of dimensions
$2,4,\dots,2k$, an \emph{odd flag} a chain of dimensions $1,3,\dots,2k-1$, and an even and an odd flag are
\emph{compatible} if their spaces together form one chain. Every flag is compatible with exactly
$d=(q+1)^k$ flags. Cames van Batenburg and Korsky join two even flags that are compatible with a common odd
flag~\cite[Section~3]{CK}. A link in their graph thus represents two compatibility steps.
In the polarity quotient~\cite[Definition~6.14]{ILMP}, one compatibility step suffices.
Each even flag $u$ is identified with the odd flag $\pi(u)$ formed by taking orthogonal complements
and reversing the order. Distinct $u$ and $v$ are joined when $u$ is compatible with $\pi(v)$
(Section~\ref{sec:graph}). Each path in the resulting graph $G$ lifts to a sequence of compatible
flags, a \emph{walk}, of the same length.

\paragraph{One Calculation Steers Walks.}
Fix a subspace $R$, and measure how far a space $F_j$ of a flag is from $R$ by the subspace distance
$\dim(F_j+R)-\dim(F_j\cap R)$. A step of a walk goes from a flag to a compatible flag: it fills each
missing rank $j$ with a space $F_j$ between the spaces $F_{j-1}$ and $F_{j+1}$ of the current flag. The distance
of the new space differs by one from the distances of both neighbouring spaces. If these two distances agree,
exactly one of the $q+1$ choices puts the new space one below their common value (Lemma~\ref{lem:step}). Taking
this choice whenever it exists makes the new distance one less than the larger neighbouring distance.
If we avoid it instead, the same statement holds for $h$ minus the distance.

We use this calculation backwards. Try to reach a space $R$ at its own rank.
If we miss, the final distance is positive and even, so it is at least two.
One step earlier one of the two neighbouring spaces had distance at least three, and so on.
A trace of $m$ steps back forces an initial distance of at least $m+2$ (Lemma~\ref{lem:trace}).
No distance exceeds $h$. Thus for $L=2k=h-1$ steps a miss is impossible.
The choices for all spaces of a target flag can be made simultaneously, so every even flag
reaches every even flag in $L$ steps (Lemma~\ref{lem:cover}).

One step earlier, at $T=L-1$, a miss can occur only at the extreme initial distance $h$,
when two spaces are complementary. Thus an odd flag $Y$ can reach an even destination $X$
in $T$ steps if $Y_r$ and $X_{h-r}$ have a nonzero intersection for each interior odd rank $r$.
This condition is also necessary. Following the ranks from $r$ down to one and back up to $h-r$
along the walk exhibits a line common to both spaces (Figure~\ref{fig:walk}).

For the overlap bound consider two odd flags
$Y,Z$ that differ at rank $r$. A $T$-step walk from $Z$ that avoids the preferred choice for $Y_r$
at every tie must end with a space complementary to $Y_r$ at rank $h-r$. Its endpoint cannot
be reached from $Y$ in $T$ steps. At most a fraction $kT/(q+1)$ of the $T$-step walks from $Z$ make
a preferred choice for $Y_r$ (Lemma~\ref{lem:overlap}).

\paragraph{Counting Private Targets.}
For a fixed starting flag $u$, its $d$ possible first steps are the odd flags $Y$ compatible
with $u$. In choosing $Y$, we fill the missing odd ranks independently. The reachability test
for a destination $X$ has one condition per missing rank. At each rank either all $q+1$
choices work or just one does. Hence we can recognize the destinations that force one
particular first step, even if several walks continue from there. There are exactly $q^{kT}$
such destinations per first step (Lemma~\ref{lem:count}), nearly $P=(q+1)^{kT}$.

Now fix a first step that corresponds to a genuine edge. After folding, a destination
that forces this step may have a shorter route via the other copy of $u$.
Lemma~\ref{lem:bridge} identifies precisely which destinations to remove.
The same overlap estimate bounds this loss and the intersection of two balls
(Lemma~\ref{lem:transfer}). For $q\ge2^{15}k^5$ these estimates suffice for Proposition~\ref{prop:suff}.

\begingroup
\setlength{\emergencystretch}{5em}
\spaceskip=\fontdimen2\font plus 2.3pt minus \fontdimen4{Related Work}\label{sec:related}

\paragraph{Distance and Stability.}
\`Alvarez and Messegu\'e Buisan~\cite{AM} showed that
for fixed $\varepsilon>0$ and $\alpha\le(1+\varepsilon)n$ the price of anarchy is of the same order as the largest equilibrium
diameter at that price. They constructed graphs of unbounded diameter that are stable against
buying additional links. Our choice of buyers allows us to handle deletions and purchases
in the same deviation.

An earlier use of finite geometry is due to Albers, Eilts, Even-Dar, Mansour and Roditty~\cite{AEE}.
Their affine planes of prime-power order $q>10$ yield strict equilibria of diameter two for
$1<\alpha<q+1$. For the basic game, Abiad, \`Alvarez and Messegu\'e~\cite{AAM} showed that every
bipartite sum swap equilibrium is complete bipartite and thus has diameter at most two.
The compatibility graph of flags is bipartite, so folding its two sides together is essential for
Theorem~\ref{thm:swap}.

\paragraph{Who Can Buy a Link?}
In the bilateral game of Corbo and Parkes~\cite{CP}, both endpoints must agree to a link and
each pays $\alpha$. At $\alpha=n$, the price of anarchy under pairwise stability is
$\Theta(\sqrt n)$, with the lower bound attained even on trees~\cite{CP,DHMZ}.
Allowing three agents to coordinate changes the picture on trees. Friedrich, Gawendowicz,
Lenzner and Zahn~\cite[Theorem~3.15]{FGLZ} showed that a tree stable against deviations by
coalitions of at most three agents costs at most $25$ times the optimum.
In the cooperative game, any agent can contribute to any link. Demaine, Hajiaghayi, Mahini
and Zadimoghaddam~\cite{DHMZcoop} proved a polylogarithmic bound for every price on the complete
host graph under collaborative equilibrium, where a coalition can revise its contributions to
one link at a time.

\paragraph{Maximum Distance.}
In the max game, each agent pays for his links and his largest distance to another agent.
Schlegel~\cite{Schlegel} used the distance-uniform graphs of Lavrov, Loh and Messegu\'e~\cite{LLM}
to prove a lower bound of $2^{\sqrt{\log_2 n}-O(\log\log n)}$ on the price of anarchy at $\alpha=1$
for infinitely many $n$. He observed that the resulting networks fail to be equilibria of the sum
game and asked about the sum game at $\alpha=Cn$ for a fixed $C>0$~\cite[Section~5]{Schlegel}.
Our examples have $\alpha=o(n)$ and leave this question open for $0<C\le1$.

\subsection{Organization}

Section~\ref{sec:suff} shows that graphs with many private targets per link and small overlaps of balls support
strict equilibria. Section~\ref{sec:graph} defines our networks, Section~\ref{sec:walks} analyses walks on flags, and
Section~\ref{sec:proofs} proves that the networks have the required properties and derives the results stated
above. Section~\ref{sec:open} lists open questions.

\endgroup

\section{A Test for All Unilateral Deviations}\label{sec:suff}

Let $G$ be a graph on $n\ge2$ vertices of maximum degree at most $d$ and
diameter at most $L$, where $d,L\ge2$ are integers. Write
\[
 P=d^{L-1},\qquad B_z=\{x:\dist_G(z,x)\le L-1\}.
\]
At most $d^i$ vertices are at distance $i$ from $z$, so
\begin{equation}\label{eq:balls}
 |B_z|\le 1+d+\dots+d^{L-1}\le\frac{P}{1-1/d}\le(1+2/d)P .
\end{equation}

\begin{definition}[Private Targets]\label{def:private}
For an edge $uv$ let $A_{uv}$ consist of the vertices $x$ at distance $L$
from $u$ for which every shortest path from $u$ to $x$ starts with $uv$.
We call these the private targets of $uv$ as seen from $u$.
\end{definition}

The order of the endpoints matters. For fixed $u$, the sets $A_{uv}$ are
disjoint and $A_{uv}\subseteq B_v$. Different shortest paths to the same
target may diverge after the first step.

\begin{proposition}\label{prop:suff}
Suppose $d\ge40$, $\rho>0$ and $200\rho\ln n\le1$. Assume that
\begin{align}
  |A_{uv}|&\ge\tfrac{15}{16}P
       &&\text{for each $u$ and each neighbour $v$ of $u$,}\label{eq:private}\\
  |B_v\cap B_z|&\le\rho P
       &&\text{for all distinct $v,z$.}\label{eq:overlap}
\end{align}
Then $G$ has diameter $L$ and is a strict sum swap equilibrium. Its edges
can be assigned to their endpoints, one buyer per edge, to give a strict
Nash equilibrium simultaneously for
\begin{equation}\label{eq:interval}
                         8P/d\le\alpha\le 5P/6 .
\end{equation}
Each agent can be made to buy half its incident edges, rounded up
or down. Every profile inducing $G$ costs at least $nL(n-(1+2/d)P)$.
\end{proposition}

The diameter and social cost assertions already follow. There is an edge,
and it has private targets. By~\eqref{eq:balls} each vertex sees at least
$n-(1+2/d)P$ vertices at distance $L$. We prove stability in two stages.
First we identify what a good assignment must achieve. Then we construct
one using the overlap bound.

\subsection{The Cost of Changing a Set of Purchases}\label{sec:certificate}

Fix an agent $u$ and an assignment with one buyer per edge. Write
$\cA_u=\bigcup_{v\in S_u}A_{uv}$. The entire requirement on the assignment
at $u$ will be
\begin{equation}\label{eq:test}
   |\cA_u\cap B_z|\le\tfrac58P
      \qquad\text{for every $z\ne u$ nonadjacent to $u$.}
\end{equation}
Figure~\ref{fig:rows} explains why the union runs over the purchases of $u$.
A bound for a single row would suffice for a single swap. An agent changing
many links may use the same new first step to serve targets in several rows.

\paragraph{What a New Link Can Do.}
Let $u$ replace $S_u$ by $S'_u$, dropping $t$ purchases and making $s$
new ones. Count every new purchase in $s$, even a link already bought by its other endpoint.
Such a duplicate costs $\alpha$ without changing the graph. Write $G'$
for the new graph. We may assume it is connected, since otherwise
the new cost is infinite.

A shortest path from $u$ in $G'$ never returns to $u$. All changed
edges are incident to $u$, so after the first step it uses only edges
of $G$. This observation gives two different bounds on a new link $uz$.

\smallskip\noindent\emph{Restoring a route.}
Consider a private target of a dropped link. If it is still within $L$
hops of $u$, a shortest path to it must begin with a new edge. Otherwise
it would have been an old shortest path avoiding the unique first step.
If the new first edge is $uz$, then $z$ was a nonneighbour of $u$.
At most $L-1$ hops remain, so the target lies in $B_z$.
By~\eqref{eq:test} the link can restore at most $5P/8$ such targets,
\emph{in total over all dropped links}.

\smallskip\noindent\emph{Shortening a route.}
A destination now closer than before must also be reached by a new
first edge. Assign the saving to one such edge $uz$. If the destination
was $i$ hops from $z$ in $G$, the new route has length at least $1+i$.
The saving is at most $L-1-i$ and is positive only for $i\le L-2$.
Thus the total saving assigned to one edge is at most
\begin{equation}\label{eq:savings}
 \sum_{i=0}^{L-2}(L-1-i)d^i
 \le \frac Pd \sum_{j\ge0}\frac{j+1}{d^j}
 =\frac{P}{d(1-1/d)^2}\le\frac{2P}d\le\frac{\alpha}{4},
\end{equation}
where $j=L-2-i$ and the last inequality uses the lower price bound.

\paragraph{Valuing a Lost Target.}
The $t$ dropped links have disjoint groups of at least $15P/16$ private
targets each. A new link can restore at most $5P/8$ targets across all
groups, or two thirds of the guaranteed size of one group. Thus at least
$\max\{0,15tP/16-5sP/8\}$ targets remain unrestored. Each now costs at
least one extra hop.

When the price is low, a fraction of that hop suffices. To credit each
dropped link with $p$ hops before accounting for restorations, count
a fraction $\lambda=p/(15P/16)$ of a hop per unrestored target, where
$0\le p\le15P/16$. Since $\max\{0,y\}\ge\lambda y$ for all real $y$,
\[
 \begin{aligned}
 \text{total distance increases}
   &\ge\lambda\Bigl(\tfrac{15}{16}tP-\tfrac58sP\Bigr)
        =tp-\tfrac23sp,\\
 \text{total distance decreases}
   &\le s\alpha/4 .
 \end{aligned}
\]
A restored target that becomes closer contributes only to the decreases.
Its saving is measured against the original distance.

Adding the change $(s-t)\alpha$ in purchase cost gives
\begin{equation}\label{eq:prices}
  c_u(S'_u,S_{-u})-c_u(S)
     \ \ge\ t\bigl(p-\alpha\bigr)
          +s\bigl(\tfrac34\alpha-\tfrac23p\bigr).
\end{equation}
Both coefficients are positive when $\alpha<p<9\alpha/8$.
Equating them gives $p=21\alpha/20$, allowed since
$21\alpha/20\le7P/8<15P/16$ by the upper price bound.
Both coefficients then equal $\alpha/20$, so
\begin{equation}\label{eq:margin}
  \boxed{\displaystyle
  c_u(S'_u,S_{-u})-c_u(S)
       \ \ge\ \frac{\alpha}{20}\,(s+t)
       \ =\ \frac{\alpha}{20}\,|S'_u\mathbin{\triangle} S_u|.}
\end{equation}
This holds for every replacement $S'_u$. The test~\eqref{eq:test}
is independent of the price.

\paragraph{Swaps.}
To test any edge $uv$ from $u$, temporarily let $u$ buy just this edge.
Let every other neighbour buy its edge to $u$. Now $\cA_u=A_{uv}$
and~\eqref{eq:test} follows from $A_{uv}\subseteq B_v$,
\eqref{eq:overlap} and $\rho\le1/(200\ln 2)<5/8$. The argument required
the test only at $u$. Take any price in~\eqref{eq:interval}. A swap to
a nonneighbour preserves the purchase cost and so strictly raises the
distance sum by~\eqref{eq:margin}. A deletion strictly raises the distance
sum as well, since it even raises the total cost while saving the price of
an edge. In the basic game a swap to an existing neighbour has exactly
the effect of a deletion.

\subsection{Choosing the Buyers}\label{sec:buyers}

\begin{lemma}[Choice of Buyers]\label{lem:buyers}
Under the hypotheses of Proposition~\ref{prop:suff}, one can assign a
single buyer to each edge so that every agent $u$ passes~\eqref{eq:test}
and buys either $\lfloor\deg(u)/2\rfloor$ or $\lceil\deg(u)/2\rceil$
of its edges. Given $G$, such an assignment can be found
deterministically in polynomial time.
\end{lemma}

\begin{proof}
Orient each edge from its buyer. To balance the number of purchases,
add one auxiliary vertex joined to all odd-degree vertices. Every degree
is now even, including that of the auxiliary vertex. Decompose the edges
into simple cycles by repeatedly removing a cycle. This is possible
because all remaining degrees stay even. Either direction around a
cycle gives one outgoing and one incoming edge at every vertex on it.
Removing the auxiliary edges at the end therefore gives the stated
rounding, however we choose the directions.

\paragraph{What a Cycle Direction Decides.}
Fix one ordered nonadjacent pair $u,z$ with $u\ne z$. Give an edge $uv$
at $u$ weight $|A_{uv}\cap B_z|$, assigning weight zero to an auxiliary
edge. Let $\Omega$ be the sum of these weights. The private sets are disjoint,
and each single weight is small, since $v\ne z$ and $A_{uv}\subseteq B_v$.
With $\mu=\max_{v\ne w}|B_v\cap B_w|$, we have
\[
   \Omega\le |B_z|\le\tfrac{21}{20}P,\qquad
   0\le |A_{uv}\cap B_z|\le \mu\le\rho P .
\]
Here $\mu>0$ since adjacent vertices lie in both their balls.

For each cycle through $u$, write $a$ for the weight on its outgoing edge
and $b$ for the weight on its incoming edge. Reversing the cycle exchanges
$a$ and $b$ (Figure~\ref{fig:cycle}). At the end, the quantity we want to bound is
$Q=|\cA_u\cap B_z|=\sum a$. Its deviation from an even split is measured by
\[
                  2Q-\Omega=\sum(a-b).
\]
Choosing directions by independent fair coins would give
$\mathbb E Q=\Omega/2\le21P/40$. Our target is $5P/8=25P/40$.
It is enough to keep $2Q-\Omega\le P/5$ for all pairs at once.

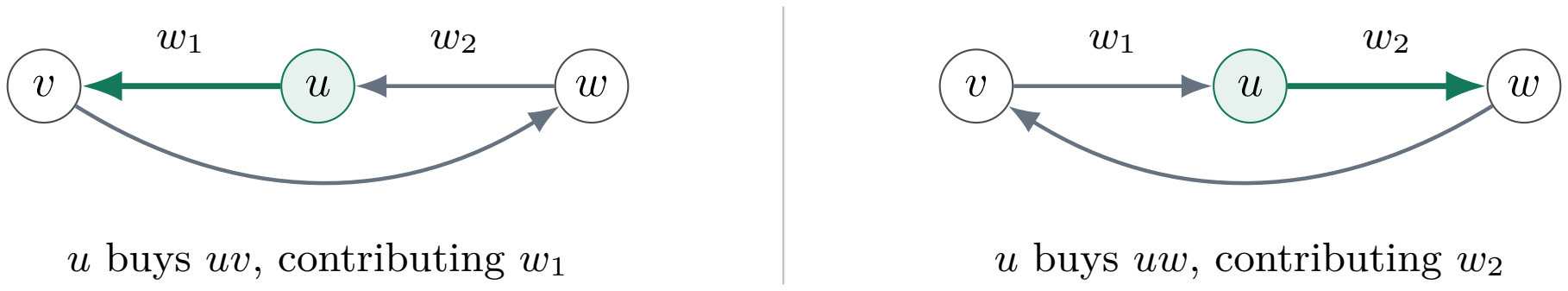
\begin{figure}[!htb]\centering
\begin{tikzpicture}[x=1cm,y=1cm,>=Latex,edge/.style={->,line width=.85pt,draw=oth},
 focus/.style={->,line width=1.3pt,draw=own}]
\foreach \i/\shift in {1/0,2/7.15}{
 \begin{scope}[xshift=\shift cm]
 \node[agent] (l\i) at (0,0) {$v$};
 \node[agent,draw=own,fill=own!10] (u\i) at (2.1,0) {$u$};
 \node[agent] (r\i) at (4.2,0) {$w$};
 \node[lab] at (1.05,.34) {$w_1$};
 \node[lab] at (3.15,.34) {$w_2$};
 \end{scope}}
\draw[focus] (u1)--(l1);
\draw[edge] (r1)--(u1);
\draw[edge] (l1) to[bend right=32] (r1);
\draw[edge] (l2)--(u2);
\draw[focus] (u2)--(r2);
\draw[edge] (r2) to[bend left=32] (l2);
\node[lab] at (2.1,-1.34) {$u$ buys $uv$, contributing $w_1$};
\node[lab] at (9.25,-1.34) {$u$ buys $uw$, contributing $w_2$};
\draw[oth!45] (5.67,.61)--(5.67,-1.52);
\end{tikzpicture}
\caption{The two orientations of a cycle through $u$. The curved arrow
represents the rest of the cycle. Reversing the cycle preserves the number
of outgoing edges at each vertex and negates its contribution to the imbalance.}
\label{fig:cycle}
\end{figure}

\paragraph{One Product for Each Pair.}
We want a large positive imbalance in one pair to outweigh small
improvements in many others. We therefore track a product whose
logarithm approximates the imbalance. Start with $\Phi_{uz}=1$ for
every pair under consideration. Each time a
cycle through $u$ is oriented, multiply $\Phi_{uz}$ by
\[
                       1+\frac{a-b}{10\mu}.
\]
Pairs whose first vertex is off the cycle keep their value.
All factors are positive. The two possible factors average to one
for each pair. Consequently one of the two directions does not increase
$\sum_{u,z}\Phi_{uz}$. Choose such a direction. At the end,
\begin{equation}\label{eq:potential}
                       \Phi_{uz}\le\sum_{u',z'} \Phi_{u'z'}< n^2
\end{equation}
for every pair, because we started with fewer than $n^2$ pairs.

\paragraph{Why the Product Detects an Excess.}
Taking logarithms almost recovers the sum of the signed differences.
For $|x|\le1/10$,
\[
   \ln(1+x)\ge x-\tfrac23x^2\ge x-|x|/15 .
\]
Indeed, $\ln(1+x)-x+\tfrac23x^2$ is minimized at zero on this interval,
since its derivative is $x(1+4x)/(3(1+x))$. Apply the estimate with $x=(a-b)/(10\mu)$.
Adding over the cycles through $u$ gives
\[
   10\mu\ln \Phi_{uz}\ge \sum(a-b)-\tfrac1{15}\sum|a-b|
             \ge 2Q-\Omega-\Omega/15 .
\]
Thus~\eqref{eq:potential} yields
\[
   2Q-\Omega\le 20\mu\ln n+\Omega/15\le P/10+P/10=P/5 .
\]
The last step uses $200\rho\ln n\le1$ and $\Omega\le21P/20$.
Thus $Q\le(21P/20+P/5)/2=5P/8$, as required.

\paragraph{Exact Computation.}
All-pairs distances give the balls and private sets. For a destination at
distance $L$ the possible first steps are exactly the neighbours at
distance $L-1$ from it. All weights and $\mu$ are integers at most $n$.
After $j$ cycles every product can be stored over the common denominator
$(10\mu)^j$. The numerators have $O(j\log n)$ bits, and there are at most
$O(n^2)$ cycles. Comparing the two sums requires only rational arithmetic.
\end{proof}

Applying~\eqref{eq:margin} with this assignment at every vertex completes
the proof of Proposition~\ref{prop:suff}.
\FloatBarrier
\section{The Network and Its Two Copies}\label{sec:graph}

Fix $k\ge2$ and a prime power $q$. We will only need a lower bound on
$q$ when we apply Proposition~\ref{prop:suff}. Put
\[
  h=2k+1,\qquad V=\F_q^{\,h},\qquad L=2k,\qquad T=L-1,\qquad
  d=(q+1)^k,\qquad P=d^T.
\]
We describe the bipartite compatibility graph $H$ of Cames van Batenburg
and Korsky~\cite[Section~3]{CK} and its polarity quotient due to Isham,
Lakhotia, Monroe and Petrini~\cite[Section~6]{ILMP}. We use the latter
graph with loops removed. Its order, maximum degree and diameter are
known~\cite[Theorem~1.1]{ILMP}. To check the equilibrium conditions
we need finer information. Which first steps can reach a given destination,
and how many destinations can two different first steps have in common?

\subsection{Flags and Compatibility}

A complete flag is a chain
$0=F_0\subset F_1\subset\dots\subset F_h=V$ with $\dim F_j=j$.
We call $j$ the rank of $F_j$. Keep just ranks $2,4,\dots,2k$ to obtain
an \emph{even flag}, or just ranks $1,3,\dots,2k-1$ to obtain an
\emph{odd flag}. We adjoin the boundary spaces $0,V$ to both types.
The other ranks are called interior. Two flags of opposite types are
\emph{compatible} if their spaces interleave to give a complete flag.
The graph $H$ is bipartite, with the two types as its sides and compatibility
as adjacency.

Given one flag, we can fill each missing interior rank $j$ independently.
To choose $F_j$ between $F_{j-1}$ and $F_{j+1}$ we choose a line in
$F_{j+1}/F_{j-1}$. Here and below a line means a one-dimensional subspace.
The quotient has dimension two, hence $(q^2-1)/(q-1)=q+1$ lines. There
are $k$ missing ranks, so each vertex of $H$ has degree $d$.
Counting the edges of $H$ from either side gives $d$ times the size
of that side. Thus the two sides have the same size, say $n$.
Counting complete flags by choosing successive lines in the quotient gives
$n=d^{-1}\prod_{i=1}^{h}\frac{q^i-1}{q-1}$, since each even flag has
$d$ completions. See also~\cite[Proposition~3.1]{CK} and~\cite[Proposition~6.16]{ILMP}.
We will get the bounds on $n$ needed here directly from the first steps.

\subsection{Folding by Orthogonal Complementation}

Use the standard dot product on $V$. The orthogonal complement reverses
inclusion, has dimension $\dim U^\perp=h-\dim U$, and satisfies
$(U^\perp)^\perp=U$. These facts need only nondegeneracy and hold also
in characteristic two. We never assume that $U\cap U^\perp=0$.
Taking orthogonal complements and reversing the order gives a flag
$\pi(F)$ with $\pi(F)_{h-j}=F_j^\perp$. As $h$ is odd, this involution
interchanges the two sides of $H$ and preserves compatibility.
Such an involution is a \emph{polarity}. This is the polarity of
Isham, Lakhotia, Monroe and Petrini~\cite[Theorem~6.13 and Definition~6.14]{ILMP}
for the standard dot product. Their quotient has the pairs $\{u,\pi(u)\}$
as vertices. We represent each pair by its unique even flag $u$.

\begin{definition}[Folded Network]\label{def:network}
The agents are the even flags. Write $u\sim v$ when $u$ is compatible
with $\pi(v)$. The network $G$ joins $u$ and $v$ precisely when
$u\sim v$ and $u\ne v$.
\end{definition}

The relation is symmetric, because applying $\pi$ gives the equivalent
condition that $v$ is compatible with $\pi(u)$. These are exactly the
two ways the pairs can be adjacent in the quotient.
%Revision: Isham et al. call the polarity beta and write P_beta (their Definition 6.14 and Section 2.3).
\rev{In the notation of~\cite{ILMP}, where our $\pi$ is their orthogonal-complement
polarity $\beta$, the relation $\sim$ describes $P_{\beta}(\mathbb C(k,q))$ and $G$ is
$\overline{P_{\beta}(\mathbb C(k,q))}$; the bar means that loops are deleted.} We allow $u\sim u$ when counting walks. This gives exactly $d$ choices from each agent, including
a possible stay. The graph $G$ itself is simple, with degrees $d$ or $d-1$.
For the coordinate flag $u_j=\spn{e_1,\dots,e_j}$, where $e_1,\dots,e_h$
is the standard basis, $\pi(u)_1=\spn{e_h}$ is not contained in $u_2$.
Thus this vertex has degree $d$.

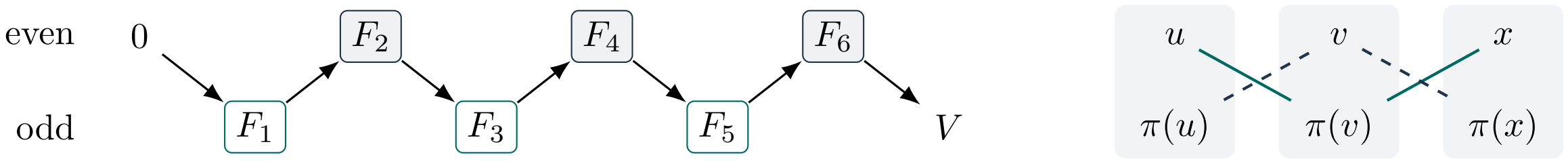
\begin{figure}[!htb]\centering
\begin{tikzpicture}[x=1.13cm,y=.77cm,>=Latex,every node/.style={font=\small}]
\foreach \i in {0,...,7}{
 \ifodd\i\coordinate (r\i) at (\i,-1.15);\else\coordinate (r\i) at (\i,0);\fi}
\foreach \i in {2,4,6}\node[fill=ink!7,draw=ink,rounded corners=2pt,inner sep=3pt] (a\i) at (r\i) {$F_{\i}$};
\foreach \i in {1,3,5}\node[draw=teal,fill=white,rounded corners=2pt,inner sep=3pt] (a\i) at (r\i) {$F_{\i}$};
\node (a0) at (r0) {$0$};
\node (a7) at (r7) {$V$};
\foreach \i/\j in {0/1,1/2,2/3,3/4,4/5,5/6,6/7}\draw[->,semithick] (a\i)--(a\j);
\node[anchor=east] at (-.44,0) {even};
\node[anchor=east] at (-.44,-1.15) {odd};
\begin{scope}[xshift=10.12cm]
\foreach \i/\n in {0/u,1/v,2/x}{
 \fill[ink!6,rounded corners=3pt] (1.42*\i-.52,.4) rectangle (1.42*\i+.52,-1.55);
 \node (e\i) at (1.42*\i,0) {$\n$};
 \node (o\i) at (1.42*\i,-1.15) {$\pi(\n)$};}
\draw[draw=teal,thick] (e0)--(o1)--(e2);
\draw[draw=ink,thick,dashed] (o0)--(e1)--(o2);
\end{scope}
\end{tikzpicture}
\caption{On the left, inclusions interleave two compatible flags for $k=3$.
On the right, each shaded column is one agent. Alternating between the two
copies lifts $u,v,x$ to a walk in the compatibility graph. The solid and
dashed walks give the two possible lifts.}
\label{fig:flags}
\end{figure}

\subsection{From Exact Walk Lengths to Shortest Paths}\label{sec:bridge}

Think of the two flags $v,\pi(v)$ as two copies of agent $v$
(Figure~\ref{fig:flags}). As in the diameter proof of~\cite[Theorem~6.15]{ILMP},
we lift paths to $H$. This also works for walks using $\sim$, including stays.
Fixing the copy of the last vertex determines the lift uniquely, since the copies alternate.
Conversely, forgetting the copies turns any walk in $H$ into one using
$\sim$. A stay disappears when we pass to paths in $G$.

Let $N_i(v)$ be the set of endpoints of walks of \emph{exactly} $i$ steps
from $v$ using $\sim$. We abbreviate $W_v=N_T(v)$. Since $T$ is odd,
$W_v$ consists precisely of the even flags reachable from $\pi(v)$ in
$T$ steps in $H$. For a fixed destination $x$, a walk of length $L$
from $u$ to $x$ starting with the step to $v$ exists exactly when
$u\sim v$ and $x\in W_v$.
For $u\sim v$ the destinations \emph{exclusive to $v$ from $u$} are those
for which this first step is forced. They form the set
\[
        C_{uv}= W_v\setminus\!\!\bigcup_{\substack{w\sim u\\ w\ne v}}\!\! W_w .
\]
A possible stay counts among the competing first steps.

\begin{lemma}\label{lem:bridge}
For every $u$, and for every genuine edge $uv$ in the second identity,
\begin{equation}\label{eq:bridge}
      B_u=W_u\cup N_{T-1}(u),\qquad
      A_{uv}=C_{uv}\setminus W_u .
\end{equation}
\end{lemma}
\begin{proof}
Every walk of length at most $T$ can be padded to length $T$ or $T-1$
by going back and forth along an edge. Conversely, removing stays and
cycles only shortens a walk. This proves the first identity.

The key observation is that $N_{T-1}(u)$ lies in \emph{every} $W_w$ with
$u\sim w$. Simply start at $w$, step to $u$, and follow the remaining
$T-1$ steps. Since $d\ge2$, no such endpoint is exclusive. Thus among
exclusive endpoints the only ones within distance $T$ are those in $W_u$.
Every remaining endpoint has distance $L=T+1$. At this distance every
$L$-step walk is a shortest path in $G$, since a stay or a repeated
vertex would give a shorter route. Conversely, every shortest path of
length $L$ is one of these walks. Its forced first step is exactly the
condition for privacy.
\end{proof}

We now have a precise task. The $d$ sets $W_v$ with $u\sim v$ should
cover all vertices, with nearly $P$ exclusive destinations each. We also
need small intersections $W_v\cap W_z$ for distinct $v,z$. One
overlap estimate bounds both the loss in passing from $C_{uv}$ to
$A_{uv}$ and the overlap of balls needed to choose buyers. It would
be too costly to estimate $C_{uv}$ itself by subtracting all $d-1$
pairwise overlaps from $|W_v|$. We count $C_{uv}$ directly.

\section{Which First Steps Can Reach a Destination?}\label{sec:walks}

For an odd flag $Y$, write $E(Y)$ for the even flags reachable in exactly
$T=h-2$ compatibility steps, so $W_v=E(\pi(v))$. We will prove the test
\begin{equation}\label{eq:incidence}
  X\in E(Y)\quad\Longleftrightarrow\quad
  Y_r\cap X_{h-r}\ne0
          \quad\text{for every interior odd rank $r$.}
\end{equation}
In dimension five, only two tests occur. The line $Y_1$ must lie in the
hyperplane $X_4$, and the plane $X_2$ must meet $Y_3$ in at least a line.
The importance of~\eqref{eq:incidence} is that each test involves just
one choice in completing a starting flag $u$ to the first step $Y$.

\paragraph{Why an Intersection Is Necessary.}
Write $b=h-r$. In a $T$-step walk from $Y$ to $X$ in $H$, start at $Y_r$ and follow
ranks down by one for $r-1$ steps, then up by one for $b-1$ steps.
This uses exactly $T$ steps. Consecutive flags interleave, so the line at
the turn is contained in both $Y_r$ and $X_b$. This proves necessity,
including the case $r=1$ when the starting space is the line.

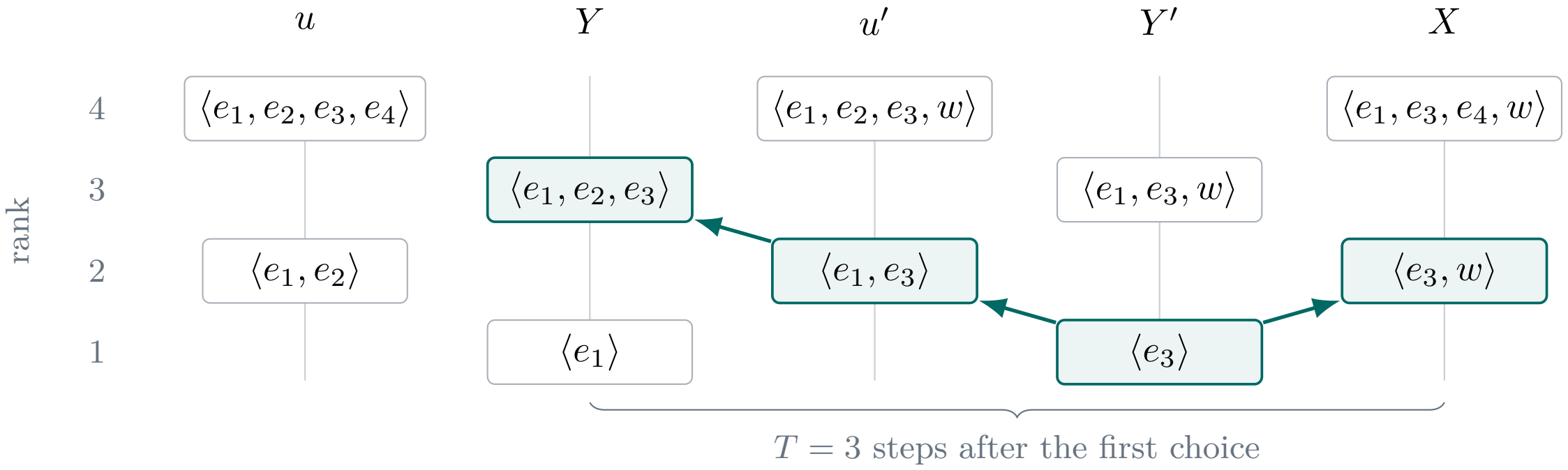
\begin{figure}[!htb]\centering
\begin{tikzpicture}[x=2.7cm,y=.77cm,>=Latex,
  cell/.style={draw=oth!55,fill=white,rounded corners=2pt,minimum width=1.94cm,
  minimum height=6mm,font=\small},use/.style={draw=teal,fill=teal!7,line width=.7pt}]
\foreach \i/\name in {0/{$u$},1/{$Y$},2/{$u'$},3/{$Y'$},4/{$X$}}{
 \node[font=\small] at (\i,5.08) {\name};
 \draw[oth!35] (\i,.65)--(\i,4.4);}
\foreach \j in {1,2,3,4}{\node[lab,text=oth] at (-.73,\j) {\j};}
\node[rotate=90,lab,text=oth] at (-1.01,2.5) {rank};
\node[cell] (a2) at (0,2) {$\spn{e_1,e_2}$};
\node[cell] (a4) at (0,4) {$\spn{e_1,e_2,e_3,e_4}$};
\node[cell] (b1) at (1,1) {$\spn{e_1}$};
\node[cell,use] (b3) at (1,3) {$\spn{e_1,e_2,e_3}$};
\node[cell,use] (c2) at (2,2) {$\spn{e_1,e_3}$};
\node[cell] (c4) at (2,4) {$\spn{e_1,e_2,e_3,w}$};
\node[cell,use] (d1) at (3,1) {$\spn{e_3}$};
\node[cell] (d3) at (3,3) {$\spn{e_1,e_3,w}$};
\node[cell,use] (f2) at (4,2) {$\spn{e_3,w}$};
\node[cell] (f4) at (4,4) {$\spn{e_1,e_3,e_4,w}$};
\draw[teal,line width=1pt,->] (d1)--(c2);
\draw[teal,line width=1pt,->] (c2)--(b3);
\draw[teal,line width=1pt,->] (d1)--(f2);
\draw[decorate,decoration={brace,amplitude=4pt,mirror},oth] (1,.38)--(4,.38)
 node[midway,below=5pt,lab] {$T=3$ steps after the first choice};
\end{tikzpicture}
\caption{A walk for $k=2$. Here $\spn{\cdots}$ denotes span, and either
$w=e_5$ or $w=e_5+e_2$ works. The arrows point from smaller to larger
spaces. For $r=3$ they show the common line $\spn{e_3}$ in $Y_3$ and $X_2$.
The two destinations force the same first step. Section~\ref{sec:count}
shows why only one is a private target.}\label{fig:walk}
\end{figure}

\subsection{One Local Choice and a Backward Argument}

Fix a subspace $R$ of dimension $r$. Use the subspace distance
\[
 D(U,R)=\dim(U+R)-\dim(U\cap R)
       =\dim U+r-2\dim(U\cap R).
\]
It lies between $0$ and $h$. At one extreme $D=0$ means $U=R$.
At the other $D=h$ means $U$ and $R$ are complementary, i.e.,
$U\cap R=0$ and $U+R=V$.

\begin{lemma}[One Choice]\label{lem:step}
Let $A\subset B$ have dimensions $j-1,j+1$. The distance from $R$
of any intermediate $j$-space differs by one from each of $D(A,R)$
and $D(B,R)$. If these two values agree, exactly one choice gives a
distance one smaller than their common value, namely
\[
                             A+(B\cap R).
\]
All other choices give a distance one larger.
\end{lemma}
\begin{proof}
On adding a dimension, the intersection with $R$ gains zero or one
dimension. This proves the first assertion. In a tie, $B\cap R$ has
one dimension more than $A\cap R$. To decrease the distance we must
already gain that dimension at the intermediate space. Equivalently
we must contain $B\cap R$, which uniquely determines the space above.
\end{proof}

Call this the \emph{preferred choice} for $R$ at a tie. Without a tie
every intermediate space has the distance midway between the two old
values. At any one position we may obey the preferences of an entire
nested family of target spaces simultaneously. Indeed, the spaces
$A+(B\cap R)$ are nested as $R$ runs along a chain, and all those that
arise at ties have the same dimension $j$.

The following argument explains the two walk lengths. If the desired
outcome fails at the end, we can follow that failure backwards, increasing
its size by one at every step.

\begin{figure}[!htb]\centering
\begin{tikzpicture}[x=3.12cm,y=.73cm,>=Latex,
 point/.style={fill=white,draw=oth!55,rounded corners=2pt,minimum width=1.94cm,
 minimum height=6.2mm,inner sep=2pt,font=\small},
 ontrace/.style={fill=flag!5,draw=flag,line width=.7pt}]
\foreach \i/\labn in {0/{start},1/{step 1},2/{step 2},3/{step 3}}{
 \node[lab] at (\i,4.95) {\labn};
 \draw[oth!35] (\i,.6)--(\i,4.38);}
\foreach \j in {1,2,3,4}\node[lab,text=oth] at (-.58,\j) {\j};
\node[rotate=90,lab,text=oth] at (-.83,2.5) {rank};
\node[point] at (0,1) {$1\mid 3$};
\node[point,ontrace] (a) at (0,3) {$124\mid \boldsymbol{5}$};
\node[point,ontrace] (b) at (1,2) {$14\mid \boldsymbol{4}$};
\node[point] at (1,4) {$1234\mid 4$};
\node[point] at (2,1) {$1\mid 3$};
\node[point,ontrace] (c) at (2,3) {$134\mid \boldsymbol{3}$};
\node[point,ontrace] (d) at (3,2) {$13\mid \boldsymbol{2}$};
\node[point] at (3,4) {$1345\mid 2$};
\draw[->,flag,thick] (d)--(c);
\draw[->,flag,thick] (c)--(b);
\draw[->,flag,thick] (b)--(a);
\end{tikzpicture}
\caption{Tracing a miss in dimension five. The target is $R=\spn{e_3,e_5}$
at rank two. Each box gives a span followed by its distance to $R$.
For example, $124$ denotes $\spn{e_1,e_2,e_4}$. Reading from left to right,
all ties for $R$ take the preferred choice. Following the arrows
from the final rank-two space gives $2,3,4,5$. The starting space at rank
three is complementary to $R$.}
\label{fig:trace}
\end{figure}
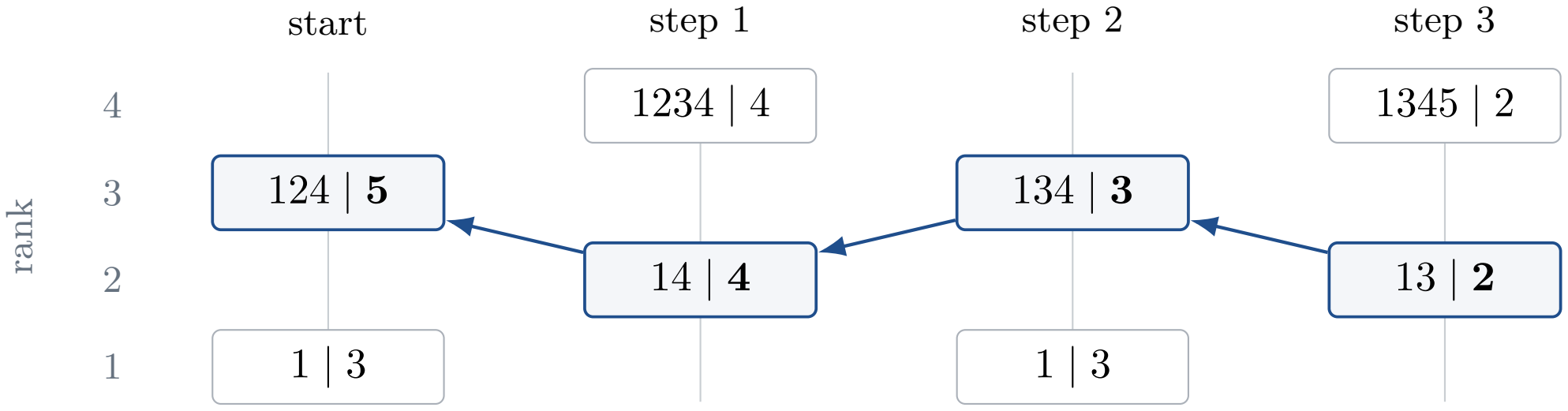

\begin{lemma}[Tracing a Failure Backwards]\label{lem:trace}
Consider a walk of $m$ steps in $H$, keeping $R$ fixed. Use one row of
the following table throughout the walk. The rule applies at every tie
for $R$.
\[
\begin{array}{@{}lccc@{}}
 \toprule
 \text{Rule}&\text{Quantity }f(U)&\text{Final rank }b&\text{Desired final space}\\
 \midrule
 \text{Take the preferred choice}&D(U,R)&r&R\\
 \text{Avoid the preferred choice}&h-D(U,R)&h-r&\text{a complement of }R\\
 \bottomrule
\end{array}
\]
If the final flag has interior rank $b$ and its space there fails the
desired condition, some interior space $U$ of the initial flag satisfies
$f(U)\ge m+2$.
\end{lemma}
\begin{proof}
At the specified final rank, $f$ is even by the formula for $D$, and
failure means $f>0$. Thus we start at value at least two.

For a new interior space $J$ between the old spaces $A,B$, both rules give
\[
                         f(J)=\max\{f(A),f(B)\}-1.
\]
At a tie each rule decreases its own quantity by one. Otherwise the new
value is midway between two values differing by two. Thus we can always
go back one step to a space of value one larger, changing rank by one.

Figure~\ref{fig:trace} shows such a trace. It cannot stop at a boundary. After $s$ steps its rank $j$ satisfies
$|j-b|\le s$, while its value is at least $2+s$. At either boundary
$j=0,h$ the value would be exactly $|j-b|$ in both rows of the table.
Thus all $m$ steps are possible.
\end{proof}

\Needspace{9\baselineskip}
\subsection{Reachability and Overlap}

\begin{lemma}[Reachability]\label{lem:cover}
Every even flag reaches every even flag in exactly $L$ steps in $H$.
From an odd flag $Y$, the even flags reachable in exactly $T$ steps
are precisely those satisfying~\eqref{eq:incidence}.
\end{lemma}
\begin{proof}
To reach $X$, take the preferred choices for all its interior spaces
simultaneously. If an interior rank $j$ of $X$ is missed after $L=h-1$
steps from an even flag, apply the first row of Lemma~\ref{lem:trace}
with $R=X_j$. Some initial space would have distance at least
$L+2=h+1$, which is impossible. This is the covering property behind
the diameter result of Cames van Batenburg and Korsky~\cite[Proposition~3.1]{CK}.
See also the proof of~\cite[Theorem~6.11]{ILMP} for the two sides of $H$.

Starting instead at $Y$ with one fewer step, a miss at $j$ forces an
initial distance of at least $T+2=h$. Thus the offending initial space
must be complementary to $X_j$. Its dimension can only be $h-j$, so
$Y_{h-j}\cap X_j=0$. This proves sufficiency in~\eqref{eq:incidence}.
The common-line argument preceding Lemma~\ref{lem:step} proved necessity.
\end{proof}

There are $d^L$ walks of length $L$ from each even flag. Consequently
$n\le d^L$ and the folded graph has diameter at most $L$.
We next show that one step earlier, two different starting flags reach
very few common destinations.

\begin{lemma}[Overlap]\label{lem:overlap}
For distinct odd flags $Y,Z$,
\[
                 |E(Y)\cap E(Z)|\le \frac{kT}{q+1}\,P .
\]
\end{lemma}
\begin{proof}
Choose one rank $r$ with $Y_r\ne Z_r$ and put $R=Y_r$. Every
$X\in E(Y)$ satisfies $X_{h-r}\cap R\ne0$. Can a walk of $T$ steps
from $Z$ end at such a flag while always avoiding the preferred choice
for $R$?

If it did, the second row of Lemma~\ref{lem:trace} would give an initial
space $U$ of $Z$ with $h-D(U,R)\ge T+2=h$. Thus $U=R$ and $Z_r=Y_r$,
contrary to the choice of $r$.

A uniformly random walk from $Z$ makes $kT$ choices. At any position,
conditional on the past, at most one of the $q+1$ options is preferred
for $R$. By a union bound, at most a $kT/(q+1)$ fraction of the $d^T=P$
walks can end in $E(Y)$. Counting endpoints instead of walks only
decreases the bound.
\end{proof}

\subsection{Counting Destinations That Force a First Step}\label{sec:count}

Fix the starting even flag $u$. A possible first step in $H$ is an odd
flag $Y$ compatible with $u$. Write $F$ for the complete flag formed
by $u,Y$. Thus $F_i=u_i$ at even interior ranks and $F_r=Y_r$ at odd
interior ranks. If $Y=\pi(v)$, the set of endpoints that force this first
step is precisely $C_{uv}$ from Section~\ref{sec:bridge}.

\Needspace{8\baselineskip}
\begin{lemma}[Exact First-Step Count]\label{lem:count}
Exactly $q^{kT}$ even flags $X$ can be reached from $u$ in $L$ steps
only by starting with $Y$. These flags are characterized by the following
condition at each interior odd rank $r$, where $b=h-r$:
\begin{equation}\label{eq:line}
 X_b\cap F_{r+1}\text{ is a line }\ell_r
 \quad\text{with}\quad
 \ell_r\subseteq F_r,\quad \ell_r\not\subseteq F_{r-1}.
\end{equation}
\end{lemma}

\begin{proof}
\emph{Which choices are forced?}
At rank $r$ we may choose any intermediate space $J$ between
$F_{r-1}$ and $F_{r+1}$. These two even spaces are fixed by $u$.
By~\eqref{eq:incidence} the only test at this rank is that $J$ meet
$X_b$ nontrivially. Set $K=X_b\cap F_{r+1}$, which has dimension at least
one since $b+(r+1)=h+1$.

If $\dim K\ge2$, all options work because every $J$ is a hyperplane
of $F_{r+1}$ and therefore meets $K$ nontrivially. If $K$ is a line
contained in $F_{r-1}$, all options contain that line. In the only
remaining case, $K$ is a line outside $F_{r-1}$. Then exactly one option
works, namely $J=F_{r-1}+K$. This is $F_r$ exactly when $K\subseteq F_r$.
Thus~\eqref{eq:line} is necessary and sufficient for forcing $F_r$.
The tests at different ranks are independent. In fact, if $a$ ranks
allow every option, exactly $(q+1)^a$ first steps work. Thus all ranks
must force their respective choices for $Y$ to be the unique first step.

\emph{How many flags satisfy the tests?}
Build $X_2,X_4,\ldots,X_{h-1}$ in increasing order. The corresponding
$r$ run downwards through $h-2,h-4,\ldots,1$. Before building $X_b$,
we maintain the invariant
\begin{equation}\label{eq:invariant}
                X_{b-2}\cap F_{r+1}=0 .
\end{equation}
This holds initially since $X_0=0$. In particular $X_{b-2}+F_{r+1}$ is a
hyperplane of $V$ because $(b-2)+(r+1)=h-1$.

There are two successive one-dimensional extensions to make. Recall
that an $(a+1)$-dimensional space has $q^{a+1}-q^a$ vectors outside
a fixed hyperplane. Each line not contained in it accounts for $q-1$
of them, so there are $q^a$ such lines.
\begin{enumerate}[label=\textup{(\roman*)},leftmargin=2em,itemsep=3pt]
\item Choose a line $\ell_r$ in $F_r$ outside $F_{r-1}$. There are
$q^{r-1}$ choices. Adjoin it to $X_{b-2}$.
\item Extend $X_{b-2}+\ell_r$ by one dimension outside $X_{b-2}+F_{r+1}$ to obtain
$X_b$. In $V/(X_{b-2}+\ell_r)$, of dimension $r+1$, the image of
$X_{b-2}+F_{r+1}$ is a hyperplane. This gives $q^r$ choices.
\end{enumerate}
Why did we choose the line first? We can now recover it from the
destination. The second extension gives $X_b\cap(X_{b-2}+F_{r+1})=X_{b-2}+\ell_r$.
Consequently $X_b\cap F_{r+1}=\ell_r$ and $X_b\cap F_{r-1}=0$,
which is exactly~\eqref{eq:invariant} for the next round.
Conversely, any valid $X_b$ recovers $\ell_r$ by~\eqref{eq:line}. Since $X_{b-2}\subset X_b$, we have
\[
 X_b\cap(X_{b-2}+F_{r+1})=X_{b-2}+(X_b\cap F_{r+1})=X_{b-2}+\ell_r .
\]
So its second extension necessarily goes outside the hyperplane, and
its image in $V/(X_{b-2}+\ell_r)$ determines the second choice uniquely.

Multiplying over the $k$ odd ranks and using $1+3+\dots+(2k-1)=k^2$ gives
\[
              \prod_{r=1,3,\dots,2k-1}q^{r-1}q^r
                 =q^{2k^2-k}=q^{kT} .\qedhere
\]
\end{proof}

\paragraph{The Two Destinations in Figure~\ref{fig:walk}.}
Here $F$ is the coordinate flag. The two rounds just counted have
$q^2q^3$ choices for $X_2$ and $q^0q$ for $X_4$, giving $q^6$ in all.
For either value of $w$ in the figure,
\[
    X_2\cap F_4=\spn{e_3},\qquad
    X_4\cap F_2=\spn{e_1}.
\]
Thus both destinations force $Y$. Now $\pi(u)$ has spaces $\spn{e_5}$
and $\spn{e_3,e_4,e_5}$. The latter meets $X_2$ in either case. By
\eqref{eq:incidence}, a three-step route from $\pi(u)$ therefore exists
exactly when $e_5\in X_4$. For $w=e_5$ this is a shortcut. For
$w=e_5+e_2$ there is no such route, and Lemma~\ref{lem:bridge} gives a
private target. Thus the first-step tests~\eqref{eq:line} agree for the two destinations,
while the shortcut test from $\pi(u)$ distinguishes them.
\FloatBarrier
\section{From Flags to Equilibria}\label{sec:proofs}

\begin{lemma}[Size, Private Targets and Balls]\label{lem:transfer}
Let $\eta=2k^2/q$. The folded network satisfies
\[
 \begin{aligned}
 q^{2k^2}\le n\le d^L,\qquad & n\ge (1-\eta)d^L,\\
 |A_{uv}|&\ge (1-2\eta)P &&(uv\in E(G)),\\
 |B_v\cap B_z|&\le (\eta+2/d)P &&(v\ne z).
 \end{aligned}
\]
\end{lemma}
\begin{proof}
Recall $W_v=E(\pi(v))$. By Lemmas~\ref{lem:overlap} and~\ref{lem:count},
\begin{align*}
 |W_v\cap W_z|&\le\frac{kT}{q+1}\,P\le\eta P
        &&(v\ne z),\\
 |C_{uv}|&=q^{kT}=\left(1-\frac1{q+1}\right)^{kT}P
       \ge\left(1-\frac{kT}{q+1}\right)P\ge(1-\eta)P
        &&(u\sim v).
\end{align*}
For fixed $u$ the $d$ exclusive sets are disjoint. Thus
$n\ge d q^{kT}\ge q^{2k^2}$ and $n\ge(1-\eta)dP$.
The upper bound follows from coverage.

For a genuine edge $uv$, Lemma~\ref{lem:bridge} removes from $C_{uv}$
only points in $W_u$. Since $C_{uv}\subseteq W_v$ and $v\ne u$, we lose
at most $\eta P$ points. Finally $B_v=W_v\cup N_{T-1}(v)$, where
$|N_{T-1}(v)|\le d^{T-1}=P/d$. This costs at most $P/d$ at each of the
two centres when bounding the intersection of balls.
\end{proof}

\subsection{The Price and Diameter Bounds}\label{sec:mainproof}

\begin{proof}[Proof of Theorems~\ref{thm:main} and~\ref{thm:swap}]
Take $q\ge2^{15}k^5=(8k)^5$. Then $d\ge q^2\ge40$ and
$\eta\le2^{-14}k^{-3}$. Thus $1-2\eta\ge15/16$ and
$\eta+2/d\le3k^2/q$. Lemma~\ref{lem:transfer} gives both hypotheses of
Proposition~\ref{prop:suff} with $\rho=3k^2/q$ once we check
$200\rho\ln n\le1$.

The order bound gives $\ln n\le2k^2\ln(q+1)$. Put $x=q^{1/5}\ge8k$.
Using $\ln x\le x/2$ for $x\ge2$, we get
$\ln(q+1)\le\ln2+5\ln x\le3x$. Hence
\[
 200\rho\ln n\le1200\,k^4\,\frac{\ln(q+1)}q
        \le3600\left(\frac{k}{x}\right)^4\le\frac{3600}{4096}<1 .
\]
This is where we use the fifth power of $k$ in choosing the field size.
Proposition~\ref{prop:suff} now gives one assignment for the entire price
interval, strict swap stability and diameter exactly $L=2k$.

For the cost ratio, $n\ge(1-\eta)dP$ gives $(1+2/d)P\le2n/d$.
Since $2\le8P/d\le\alpha\le5P/6\le2n/d$, Proposition~\ref{prop:suff}
and~\eqref{eq:opt} give
\[
 \SC(S)\ge 2kn^2(1-2/d),\qquad
 \OPT(n,\alpha)\le 2n^2(1+1/d).
\]
Dividing yields $k(1-2/d)/(1+1/d)\ge k(1-3/d)$. The asymptotic
diameter assertion follows from the estimate for $k$ below.
\end{proof}

\begin{proof}[Proof of Corollary~\ref{cor:asym}]
The least admissible power of two satisfies
$2^{15}k^5\le q_k<2^{16}k^5$. Thus
$\ln n_k=\Theta(k^2\log k)$ by the order bounds and
$\ln\ln n_k=\Theta(\log k)$. Dividing yields the asserted order of $k$,
and $d\to\infty$ gives the ratio. To see uniformity, the entire interval
lies between
\[
  n_k^{\,1-1/k}\ \le\ d^{2k-2}\ \le\ \alpha
                 \ \le\ 2n_k/d .
\]
Consequently $\alpha/n_k\le2/d$ and
$1-1/k\le\log\alpha/\log n_k\le1$.
\end{proof}

\begin{proof}[Proof of Corollary~\ref{cor:price}]
Fix $k$ for the moment and let $q$ grow through the powers of two.
Lemma~\ref{lem:transfer} gives $n=(1+o(1))d^{2k}$. Up to constant factors,
the two ends of the price interval are therefore
$n^{1-1/k}$ and $n^{1-1/(2k)}$. We want the exponent of the prescribed
price to lie strictly between these exponents, i.e.,
\[
                     \frac1{2k}<\varepsilon<\frac1k .
\]
Take the largest integer strictly below $1/\varepsilon$, namely
$k=\lceil1/\varepsilon\rceil-1$. Then $k\ge2$ and
$k<1/\varepsilon\le k+1<2k$, as required. This choice also covers
integer $1/\varepsilon$, when taking $k=1/\varepsilon$ would put us
at a boundary. Since both inequalities are strict,
$8P/d=o(n^{1-\varepsilon})$ and $n^{1-\varepsilon}=o(5P/6)$.
Theorem~\ref{thm:main} applies at the exact price for all large $q$,
with lower bound $k(1-3/d)\to k$.
\end{proof}

\ifbudget
\subsection{Positive Link Budgets}\label{sec:budgets}

In the bounded budget game~\cite{EhsaniBG}, an agent $u$ must choose
a set of exactly $b_u$ other agents, where $0\le b_u<n$. A link may be
bought by both endpoints and is usable in either direction. Agents minimize
their distance sums, with a fixed penalty $M\ge n^2$ for each unreachable
agent. The price of anarchy in this sum version compares the largest
diameter of a Nash equilibrium with the smallest feasible diameter.

\begin{corollary}\label{cor:budget}
The profile of Theorem~\ref{thm:main} can be chosen so that, with
$b_u=|S_u|$, every budget is either $\lfloor(d-1)/2\rfloor$ or
$\lceil d/2\rceil$. These budgets are positive. For every $M\ge n^2$
the same profile is a strict budget equilibrium of diameter $2k$,
whereas the minimum feasible diameter is two. Thus the price of anarchy
is at least $k$.
\end{corollary}
\begin{proof}
Use the balanced assignment of Lemma~\ref{lem:buyers}. All degrees
are $d-1$ or $d$, so rounding half the degree gives one of the two
stated integers. A budget-preserving change leaves the purchase cost
unchanged. If the resulting graph is connected, strictness in the
priced game makes the distance sum increase. Otherwise it grows to at
least $M\ge n^2$, from at most $(n-1)^2$.

For feasibility, fix a centre. Every other agent buys a link to it,
and all agents fill their remaining budgets arbitrarily with distinct
legal choices for each agent. This gives diameter at most two.
Diameter one would require $\binom n2$ links, but
$\sum_u b_u=|E(G)|<\binom n2$ since $G$ has diameter $2k>1$.
\end{proof}
\fi

\section{Open Questions}\label{sec:open}

Corollary~\ref{cor:asym} and the upper bound $2^{O(\sqrt{\log n})}$ in~\cite{DHMZ} leave a wide gap for
the largest price of anarchy as a function of $n$. Our prices satisfy $\alpha/n\to0$; Schlegel asks whether the
price of anarchy is unbounded at $\alpha=Cn$ for a fixed $C>0$~\cite[Section~5]{Schlegel}. Since the price of
anarchy is bounded for $\alpha>(1+\varepsilon)n$ for every fixed $\varepsilon>0$~\cite{AM}, only $C\le1$
remains open. At the exact price $n^{1-\varepsilon}$, is
$\limsup_{n\to\infty}\PoA(n,n^{1-\varepsilon})=O(1/\varepsilon)$ as $\varepsilon\to0$, which would match
Corollary~\ref{cor:price} up to a constant factor?\ifbudget{} In Corollary~\ref{cor:budget} the budgets take at most two consecutive
values. The authors of~\cite[Section~8 of the arXiv version]{EhsaniBG} also suggest studying equal
budgets. Can equilibrium diameters be unbounded if all agents have the same positive budget?\fi

\section*{Acknowledgments}
Our Lean formalization incorporates ten unmodified Lean source files from the
\href{https://github.com/woutercvb/wewantmoore/tree/d59bd80ea93fabb9faf769e790ab47692645e022}{companion repository}
of Wouter Cames van Batenburg and Samuel Korsky~\cite{CK}. These files provide the
definitions of flags and the counting and routing results we use.

\section*{Use of Generative AI}
We used generative AI in the discovery of the counterexample and the development
of the proofs. 
In particular, we used OpenAI's ChatGPT (mostly Astra 6.3 and 6) to develop the construction
and the argument that rules out deviations involving arbitrarily many links.
ChatGPT also generated our Lean~4 formalization~\cite{ABGLLean}. We used Anthropic's
Claude (Opus 5.5 and Fable 5.2) to review the proofs, check small instances computationally and identify
related work. Both systems helped us draft and revise the manuscript.
The authors take responsibility for the content of this paper.

\bibliographystyle{alpha}
\AddToHook{cmd/thebibliography/after}{\setlength{\itemsep}{2pt plus 1pt minus 1pt}}
\bibliography{references}

\newcommand{\etalchar}[1]{$^{#1}$}
\begin{thebibliography}{AEED{\etalchar{+}}06}

\bibitem[A{\`A}M24]{AAM}
Aida Abiad, Carme {\`A}lvarez, and Arnau Messegu{\'e}.
\newblock The diameter of sum basic equilibria games.
\newblock {\em Theoretical Computer Science}, 1018:114807, 2024.
\newblock
  \href{https://doi.org/10.1016/j.tcs.2024.114807}{doi:10.1016/j.tcs.2024.114807}.

\bibitem[ABGL26]{ABGLLean}
Morteza Alimi, Davide Bil{\`o}, Hans Gawendowicz, and Pascal Lenzner.
\newblock {Lean} formalization for {The Price of Anarchy of the Sum Network
  Creation Game Is Not Constant}.
\newblock {GitHub} repository, 2026.
\newblock
  \href{https://github.com/kchromatic/sum-ncg-poa-lean}{\nolinkurl{github.com/kchromatic/sum-ncg-poa-lean}}.

\bibitem[ADH{\etalchar{+}}14]{ADHKL}
Noga Alon, Erik~D. Demaine, MohammadTaghi Hajiaghayi, Panagiotis Kanellopoulos,
  and Tom Leighton.
\newblock Correction: {Basic} network creation games.
\newblock {\em SIAM Journal on Discrete Mathematics}, 28(3):1638--1640, 2014.
\newblock \href{https://doi.org/10.1137/140955343}{doi:10.1137/140955343}.

\bibitem[ADHL13]{ADHL}
Noga Alon, Erik~D. Demaine, MohammadTaghi Hajiaghayi, and Tom Leighton.
\newblock Basic network creation games.
\newblock {\em SIAM Journal on Discrete Mathematics}, 27(2):656--668, 2013.
\newblock \href{https://doi.org/10.1137/090771478}{doi:10.1137/090771478}.

\bibitem[AEED{\etalchar{+}}06]{AEE}
Susanne Albers, Stefan Eilts, Eyal Even-Dar, Yishay Mansour, and Liam Roditty.
\newblock On {Nash} equilibria for a network creation game.
\newblock In {\em Proceedings of the 17th Annual ACM--SIAM Symposium on
  Discrete Algorithms (SODA)}, pages 89--98, 2006.
\newblock
  \href{https://doi.org/10.1145/1109557.1109568}{doi:10.1145/1109557.1109568}.

\bibitem[{\`A}M17]{AMstructure}
Carme {\`A}lvarez and Arnau Messegu{\'e}.
\newblock Network creation games: Structure vs anarchy.
\newblock \href{https://arxiv.org/abs/1706.09132}{arXiv:1706.09132}, 2017.

\bibitem[{\`A}MB23]{AM}
Carme {\`A}lvarez and Arnau Messegu{\'e}~Buisan.
\newblock On the {PoA} conjecture: Trees versus biconnected components.
\newblock {\em SIAM Journal on Discrete Mathematics}, 37(2):1030--1052, 2023.
\newblock \href{https://doi.org/10.1137/21M1466426}{doi:10.1137/21M1466426}.

\bibitem[BL18]{BL}
Davide Bil{\`o} and Pascal Lenzner.
\newblock On the tree conjecture for the network creation game.
\newblock In {\em 35th Symposium on Theoretical Aspects of Computer Science
  (STACS)}, volume~96 of {\em LIPIcs}, pages 14:1--14:15, 2018.
\newblock
  \href{https://doi.org/10.4230/LIPIcs.STACS.2018.14}{doi:10.4230/LIPIcs.STACS.2018.14}.

\bibitem[CP05]{CP}
Jacomo Corbo and David~C. Parkes.
\newblock The price of selfish behavior in bilateral network formation.
\newblock In {\em Proceedings of the 24th Annual ACM Symposium on Principles of
  Distributed Computing (PODC)}, pages 99--107, 2005.
\newblock
  \href{https://doi.org/10.1145/1073814.1073833}{doi:10.1145/1073814.1073833}.

\bibitem[CvBK26]{CK}
Wouter Cames~van Batenburg and Samuel Korsky.
\newblock Asymptotically attaining the {Moore} bound.
\newblock \href{https://arxiv.org/abs/2608.03965}{arXiv:2608.03965}, 2026.

\bibitem[DHMZ09]{DHMZcoop}
Erik~D. Demaine, MohammadTaghi Hajiaghayi, Hamid Mahini, and Morteza
  Zadimoghaddam.
\newblock The price of anarchy in cooperative network creation games.
\newblock In {\em 26th International Symposium on Theoretical Aspects of
  Computer Science (STACS)}, volume~3 of {\em LIPIcs}, pages 301--312, 2009.
\newblock
  \href{https://doi.org/10.4230/LIPIcs.STACS.2009.1839}{doi:10.4230/LIPIcs.STACS.2009.1839}.

\bibitem[DHMZ12]{DHMZ}
Erik~D. Demaine, MohammadTaghi Hajiaghayi, Hamid Mahini, and Morteza
  Zadimoghaddam.
\newblock The price of anarchy in network creation games.
\newblock {\em ACM Transactions on Algorithms}, 8(2), 2012.
\newblock Article 13. Preliminary version in {PODC} 2007.
  \href{https://doi.org/10.1145/2151171.2151176}{doi:10.1145/2151171.2151176}.

\bibitem[DV22]{DVfirst}
Jack Dippel and Adrian Vetta.
\newblock An improved bound for the tree conjecture in network creation games.
\newblock In {\em 15th International Symposium on Algorithmic Game Theory
  (SAGT)}, volume 13584 of {\em Lecture Notes in Computer Science}, pages
  241--257, 2022.
\newblock
  \href{https://doi.org/10.1007/978-3-031-15714-1_14}{doi:10.1007/978-3-031-15714-1\_14}.

\bibitem[DV24]{DV}
Jack Dippel and Adrian Vetta.
\newblock One $n$ remains to settle the tree conjecture.
\newblock In {\em 41st International Symposium on Theoretical Aspects of
  Computer Science (STACS)}, volume 289 of {\em LIPIcs}, pages 28:1--28:16,
  2024.
\newblock
  \href{https://doi.org/10.4230/LIPIcs.STACS.2024.28}{doi:10.4230/LIPIcs.STACS.2024.28}.

\bibitem[ESFF{\etalchar{+}}15]{EhsaniBG}
Shayan Ehsani, Saber Shokat~Fadaee, MohammadAmin Fazli, Abbas Mehrabian, Sina
  Sadeghian~Sadeghabad, MohammadAli Safari, and Morteza Saghafian.
\newblock A bounded budget network creation game.
\newblock {\em {ACM} Transactions on Algorithms}, 11(4), 2015.
\newblock Article 34.
  \href{https://doi.org/10.1145/2701615}{doi:10.1145/2701615}. Full version:
  \href{https://arxiv.org/abs/1111.0554}{arXiv:1111.0554}.

\bibitem[FGLZ23]{FGLZ}
Tobias Friedrich, Hans Gawendowicz, Pascal Lenzner, and Arthur Zahn.
\newblock The impact of cooperation in bilateral network creation.
\newblock In {\em Proceedings of the ACM Symposium on Principles of Distributed
  Computing (PODC)}, pages 321--331, 2023.
\newblock
  \href{https://doi.org/10.1145/3583668.3594588}{doi:10.1145/3583668.3594588}.

\bibitem[FLM{\etalchar{+}}03]{FLMPS}
Alex Fabrikant, Ankur Luthra, Elitza Maneva, Christos~H. Papadimitriou, and
  Scott Shenker.
\newblock On a network creation game.
\newblock In {\em Proceedings of the 22nd Annual ACM Symposium on Principles of
  Distributed Computing (PODC)}, pages 347--351, 2003.
\newblock
  \href{https://doi.org/10.1145/872035.872088}{doi:10.1145/872035.872088}.

\bibitem[GHLL16]{GHLL}
Ronald Graham, Linus Hamilton, Ariel Levavi, and Po-Shen Loh.
\newblock Anarchy is free in network creation.
\newblock {\em ACM Transactions on Algorithms}, 12(2):15:1--15:10, 2016.
\newblock \href{https://arxiv.org/abs/1307.3113}{arXiv:1307.3113}.

\bibitem[ILMP26]{ILMP}
Kelly Isham, Kartik Lakhotia, Laura Monroe, and Fabrizio Petrini.
\newblock {Kronecker} products, polarity quotients and large graph
  constructions.
\newblock \href{https://arxiv.org/abs/2608.27253v2}{arXiv:2608.27253v2}, 2026.

\bibitem[Lin03]{Lin}
H.~Lin.
\newblock On the price of anarchy of a network creation game, December 2003.
\newblock Class final project.

\bibitem[LLM19]{LLM}
Mikhail Lavrov, Po-Shen Loh, and Arnau Messegu{\'e}.
\newblock Distance-uniform graphs with large diameter.
\newblock {\em SIAM Journal on Discrete Mathematics}, 33(2):994--1005, 2019.
\newblock \href{https://doi.org/10.1137/17M115791X}{doi:10.1137/17M115791X}.

\bibitem[MMM15]{MMM}
Akaki Mamageishvili, Mat{\'u}{\v{s}} Mihal{\'a}k, and Dominik M{\"u}ller.
\newblock Tree {Nash} equilibria in the network creation game.
\newblock {\em Internet Mathematics}, 11:472--486, 2015.
\newblock
  \href{https://doi.org/10.1080/15427951.2015.1016248}{doi:10.1080/15427951.2015.1016248}.

\bibitem[MS13]{MS}
Mat{\'u}{\v{s}} Mihal{\'a}k and Jan~Christoph Schlegel.
\newblock The price of anarchy in network creation games is (mostly) constant.
\newblock {\em Theory of Computing Systems}, 53:53--72, 2013.
\newblock
  \href{https://doi.org/10.1007/s00224-013-9459-y}{doi:10.1007/s00224-013-9459-y}.

\bibitem[Sch26]{Schlegel}
Christoph Schlegel.
\newblock The price of anarchy in the max-distance network creation game is not
  constant.
\newblock \href{https://arxiv.org/abs/2609.17395}{arXiv:2609.17395}, 2026.

\end{thebibliography}
\end{document}